\documentclass[11pt,reprint,preprintnumbers,nofootinbib,amsmath,amssymb]{revtex4}
\usepackage{float}
\usepackage{indentfirst}
\usepackage{amsmath,amssymb,epsfig,subfigure}
\allowdisplaybreaks[4]
\usepackage{graphicx}
\usepackage[export]{adjustbox}
\usepackage{color}
\usepackage{multirow}
\usepackage{booktabs}
\usepackage{changes}
\usepackage{footnote}
\usepackage{mathrsfs} 
\usepackage[shortcuts]{extdash}

\usepackage{hyperref}
\hypersetup{colorlinks=true,linkcolor=blue,citecolor=magenta}

\begin{document}
\renewcommand{\baselinestretch}{1.15}
\makeatletter
\renewcommand{\thesubfigure}{\alph{subfigure}}
\renewcommand{\@thesubfigure}{(\thesubfigure)\hskip\subfiglabelskip}
\makeatother

\title{Asymptotically flat boson stars in nonminimally coupled vector-tensor gravity}
\preprint{}

\author{Long-Xing Huang$^{a,b}$, Ke Yang$^{c}$, and Yong-Qiang Wang$^{a,b}$\footnote{E-mail: yqwang@lzu.edu.cn, corresponding author}}

\affiliation{$^{a}$ Lanzhou Center for Theoretical Physics, Key Laboratory of Theoretical Physics of Gansu Province, School of Physical Science and Technology, Lanzhou University, Lanzhou 730000, China\\
 $^{b}$ Institute of Theoretical Physics $\&$ Research Center of Gravitation, Lanzhou University, Lanzhou 730000, China\\
$^{c}$ School of Physical Science and Technology, Southwest University, Chongqing 400715, China}


\begin{abstract}

    Boson stars (BSs) are self-gravitating bound states formed by a macroscopic Bose-Einstein condensate. In this paper, we investigate static, spherically symmetric boson stars in the framework of a vector-tensor theory that allows for Lorentz symmetry breaking and includes a nonminimal coupling between a vector field and the Ricci tensor, and obtain a class of asymptotically flat solutions. In particular, for negative coupling constants, as the frequency of the scalar field decreases, both the Arnowitt-Deser-Misner (ADM) mass and the particle number can become much larger than in the corresponding model in general relativity. For sufficiently massive solutions, the metric components $-g_{tt}$ and $g_{rr}$ can become very small. The maximum compactness can approach that of a Schwarzschild black hole and markedly exceed that of mini boson stars (mini BSs) in general relativity, even when the negative coupling constant is close to zero. Moreover, when the asymptotic value of the vector field is zero, the solutions continuously approach pure boson stars in general relativity as the frequency increases toward its maximum and the vector field gradually vanishes.
\end{abstract}


\maketitle
\newpage

\section{INTRODUCTION}\label{sec: introduction}
In recent years, the shadow images of the supermassive compact objects M87* and Sagittarius A* have provided compelling observational evidence for the existence of black holes (BHs). However, the concept of BHs faces several theoretical problems. R. Penrose's singularity theorem~\cite{Penrose:1964wq} states that, under suitable energy and causality conditions, gravitational collapse leading to the formation of a trapped surface in general relativity (GR) inevitably results in spacetime singularities, characterized by null geodesic incompleteness. Although such singularities arise within the mathematical framework of GR, their physical interpretation remains a fundamental theoretical challenge~\cite{Kerr:2023rpn}. Several approaches have been proposed to address this issue.

One possibility is to extend general relativity. In this respect, introducing higher-curvature terms into the gravitational action is one of the most straightforward options~\cite{Clifton:2011jh}. Another common strategy is to introduce additional fields that couple to gravity either minimally or nonminimally. The latter case may include scalar–tensor theories, vector-tensor theories, and theories involving additional tensor fields~\cite{Heisenberg:2018vsk}.

An early example of coupling additional fields to gravity is the minimal coupling of the electromagnetic vector field in Einstein–Maxwell theory~\cite{Reissner:1916cle}. In 1976, under certain conditions including charge conservation, Horndeski extended this theory to the most general second-order vector-tensor theory of electromagnetism~\cite{Horndeski:1976gi}. Relaxing these conditions allows for the construction of more general second-order vector-tensor theories~\cite{Tasinato:2014eka}. Nonminimal couplings also have a long history. An early example is Scherrer's 1941 proposal, in which a scalar field was coupled to the Ricci scalar~\cite{Scherrer1941,Goenner:2012cq}. For vector fields, early studies by C.~M.~Will, K.~Nordtvedt, and R.~W.~Hellings considered simple nonminimal couplings linear in curvature~\cite{Will:1972zz,Hellings:1973zz}. These theories  offer explanations for certain cosmological and astrophysical phenomena beyond the predictions of GR without invoking exotic matter content~\cite{Will:2014kxa,Berti:2015itd}. As in scalar–tensor gravity, these theories can be further generalized to include higher-order curvature terms or interactions involving derivatives of the vector field~\cite{Heisenberg:2014rta,Geng:2015kvs,DeFelice:2016cri,DeFelice:2016yws,Chagoya:2016aar}.

Within this broader framework, bumblebee gravity has attracted considerable attention as a vector-tensor model featuring a nonminimal coupling between the vector field $B_{\mu}$ and the Ricci tensor $R_{\mu\nu}$, together with a vector potential that allows spontaneous Lorentz symmetry breaking~\cite{Kostelecky:2003fs,Bailey:2006fd}. Such symmetry breaking may provide an observable low-energy signature of quantum-gravity effects, offering a potential avenue for probing physics associated with otherwise inaccessible Planck-scale energies~\cite{Kostelecky:1988zi}. In bumblebee gravity, the potential of the bumblebee field is required to attain its minimum at $\langle B_{\mu} \rangle=b_{\mu}$ and $b^{\mu}b_{\mu}=b^2$.

 There are two distinct approaches to constructing solutions in bumblebee gravity. The first solves for the dynamical vector field with a specified potential $V=V(B^\lambda B_\lambda\mp b^2)$, setting $b^2$ as a constant parameter~\cite{Paramos:2014mda}. The second assumes that the vector field is frozen at its vacuum expectation value (VEV), where the potential reaches its minimum. Consequently, the particular form of the potential becomes irrelevant to the background field equations. Conditions such as a constant magnitude~\cite{Casana:2017jkc} or vanishing divergence~\cite{Bertolami:2005bh} are often imposed on the vector field in the literature. However, these assumptions are not unique, and the resulting configurations do not necessarily satisfy the equation of motion for the vector field in the presence of other matter.
 
 One possible way to address this issue is to introduce a direct coupling between the bumblebee field and matter~\cite{Liu:2024axg,Li:2025tcd,Li:2026tae}. Alternatively, some studies~\cite{Xu:2022frb,
Xu:2023xqh,Ji:2024aeg} have treated the vacuum background as a particular solution of the theory arising from spontaneous Lorentz symmetry breaking, requiring the background vector field to satisfy its equation of motion without additional constraints on the vacuum configuration of the vector. In this approach, both the potential and its first derivative $V_\mathcal{B}\equiv\frac{\mathrm{d}V}{\mathrm{d}(B^\lambda B_\lambda)}$ vanish on the background solution. Therefore, when perturbations are not considered, the field equations coincide with those of the corresponding nonminimally coupled vector-tensor theory without a vector potential~\cite{Ji:2024aeg}. For this reason, although Lorentz symmetry breaking can still occur, the corresponding vector-tensor theory differs from the traditional bumblebee gravity in the strict sense. Very recently, going beyond the restriction $V=V_\mathcal{B}=0$ on the background, Z.~Luo et al.~\cite{Luo:2026oxw} constructed neutron stars. The resulting model, however, belongs to the ordinary massive vector-tensor theory with a vector potential rather than to bumblebee gravity.

Besides modifying gravity, avoiding singularities within the framework of GR remains a central issue in theoretical physics. In this context, numerous models of compact stars that can serve as black hole mimickers have been proposed~\cite{Carballo-Rubio:2025fnc,Bambi:2025wjx}. These compact objects can closely resemble BHs in their external gravitational properties, while possessing neither singularities nor event horizons. Boson stars (BSs)~\cite{Schunck:2003kk,Liebling:2012fv} are a class of such objects. The concept of BSs originated from Wheeler's ``geon" (gravitational electromagnetic entity)~\cite{Wheeler:1955zz}. In the 1960s, D. Kaup~\cite{Kaup:1968zz} replaced the electromagnetic field in Wheeler's idea with a complex scalar field, solved the Einstein–Klein–Gordon equations, and obtained the first BS solution, known as a mini BS. Subsequently, Ruffini and Bonazzola further studied it, revealing that boson stars are essentially macroscopic Bose-Einstein condensates held together by their own gravity~\cite{Ruffini:1969qy}. 

Beyond serving as black hole mimickers~\cite{Guzman:2009zz}, BSs exhibit observational signatures that set them apart from BHs. For instance, the merger of binary BS systems yields distinctive gravitational-wave signals—with specific waveforms, frequencies, and durations—that better fit the data from certain gravitational-wave events than signals from black hole mergers~\cite{CalderonBustillo:2020fyi, CalderonBustillo:2022cja}. Furthermore, oscillating BSs, composed of real scalar fields, can produce periodic caustic-crossing gravitational lensing, offering another distinctive target for time-domain astronomy~\cite{Yang:2025yej}. Over the past few years, BSs have also been studied in many extended theories, including higher dimensions~\cite{Blazquez-Salcedo:2019qrz}, Gauss-Bonnet gravity~\cite{Hartmann:2013tca}, Horndeski vector-tensor gravity~\cite{Brihaye:2021qvc,Brihaye:2025dlq}, teleparallel formulations~\cite{Ilijic:2020vzu,Horvat:2014xwa,Huang:2026bgc} and Palatini $f(R)$ gravity~\cite{Maso-Ferrando:2021ngp}.

Recently, Ref.~\cite{Liu:2025jjf} extended the BS model in traditional bumblebee gravity with a purely radial vector field and obtained BS solutions with a naked singularity at the origin. These boson stars exhibit a frequency dependence of mass and particle number similar to that of mini BSs in GR, but differ quantitatively in these properties. In this work, we instead consider a purely timelike vector field without imposing additional constraints on its vacuum configuration, and obtain a class of regular BS solutions exhibiting a rich variety of properties. As discussed above, these solutions can be simply regarded as BSs in a corresponding nonminimally coupled vector-tensor theory without a vector potential.

This paper is organized as follows. In Section~\ref{sec: model}, we introduce the general framework of BSs in vector-tensor gravity with nonminimal coupling. We then present numerical results in Section~\ref{sec: results}. Finally, Section~\ref{sec:conclusion} provides a brief summary of our main findings.

\section{THE GENERAL FRAMEWORK}\label{sec: model}
We first briefly introduce the boson star model in a vector-tensor framework that allows for spontaneous Lorentz symmetry breaking. The system consists of a scalar field $\Phi$ and a vector field $B_{\alpha}$ coupled to gravity, and is described by the following action:
\begin{equation}
S=\int{} d^4x\sqrt{-g}\left[\frac{R}{2\kappa}+\mathcal{L}^{(\text{B})}+\mathcal{L}^{(\Phi)}\right],
\label{eq:action}
\end{equation}
where
\begin{align}
&\mathcal{L}^{(\text{B})} = - \frac{1}{4} B^{\alpha \beta} B_{\alpha \beta} + \xi B^\alpha B^\beta R_{\alpha \beta} - V, \label{eq:LB}\\ 
&\mathcal{L}^{(\Phi)} = -\partial^{\alpha}{\Phi}^* \partial_{\alpha}\Phi - \mu^2 {\Phi}^* \Phi, \label{eq:LPhi}
\end{align}
with $\mu$ the mass of the boson. Here, $\kappa=8\pi G$, $\xi$ is the coupling constant between gravity and the bumblebee field, and $B_{\mu\nu}=\partial_{\mu}B_{\nu}-\partial_{\nu}B_{\mu}$ is the field strength.

Varying the action \eqref{eq:action} with respect to the metric, the scalar field, and the vector field yields the following equations:
\begin{gather}
R_{\mu \nu }-\frac{1}{2} g_{\mu \nu }R
=\kappa \left(T^\text{(B)}_{\mu \nu }+T^{(\Phi)}_{\mu \nu }\right),
\label{eq:Einstein_Eq}\\
\nabla^{\alpha }\nabla_{\alpha }\Phi
=\mu ^2 \Phi,
\label{eq:KG_Eq}\\
\nabla_{\nu}B^{\mu\nu}
=2\xi R^{\mu\nu} B_{\nu}
-2 B^{\mu} V_\mathcal{B},
\label{eq:Vector}
\end{gather}
where the energy-momentum tensors of the vector field $T^\text{(B)}_{\mu \nu }$ and the scalar field $T^{(\Phi)}_{\mu \nu }$ are given, respectively, by
\begin{align}
T^\text{(B)}_{\mu \nu} &= 2 V_\mathcal{B} B_{\mu} B_{\nu} - V g_{\mu \nu} - B_{\mu \alpha} B^{\alpha}{}_{\nu} - \frac{1}{4} g_{\mu \nu} B^{\alpha \beta} B_{\alpha \beta} \nonumber\\
& + \xi \bigg[ g_{\mu \nu} B^{\alpha} B^{\beta} R_{\alpha \beta} - 2 B^{\alpha} B_{\mu} R_{\nu \alpha} - 2 B^{\alpha} B_{\nu} R_{\alpha \mu} \nonumber\\
& + \nabla_{\alpha} \nabla_{\mu} (B^{\alpha} B_{\nu}) + \nabla_{\alpha} \nabla_{\nu} (B^{\alpha} B_{\mu}) \nonumber\\
&- \nabla^{\lambda} \nabla_{\lambda} (B_{\mu} B_{\nu}) - g_{\mu \nu} \nabla_{\alpha} \nabla_{\beta} (B^{\alpha} B^{\beta}) \bigg], \\
T^{(\Phi)}_{\mu \nu} &= \nabla_{\mu} \Phi^* \nabla_{\nu} \Phi + \nabla_{\mu} \Phi \nabla_{\nu} \Phi^* \nonumber - g_{\mu \nu} \left( \nabla^{\alpha} \Phi^* \nabla_{\alpha} \Phi + \mu^2 \Phi^* \Phi \right).
\end{align}

Following Ref.~\cite{Ji:2024aeg}, we assume that the potential $V$ attains its minimum at the VEV, and directly set $V_{\mathcal{B}}=V=0$ on the background. The resulting field equations coincide with those describing BSs in a general vector-tensor theory with a nonminimal coupling term $\xi B^\mu B^\nu R_{\mu\nu}$ and no vector potential. The equivalence between this vector-tensor theory and the bumblebee theory generally does not extend to perturbations of the bumblebee field~\cite{Ji:2024aeg}.

According to Noether’s theorem, since the Lagrangian \eqref{eq:LPhi} of the complex scalar field possesses a global $U(1)$ symmetry, there exists a conserved current:
\begin{equation}
J^{\mu}= \mathrm{i} (\Phi^*\partial^\mu\Phi-\Phi\partial^{\mu}\Phi^*).
\end{equation}
By integrating the time component of the above conserved current over a spacelike hypersurface $\Sigma$, one can determine the Noether charge associated with the scalar field:
\begin{equation}
Q=\int_{\Sigma} J^{t} \mathrm{d}V.
\end{equation}
This charge corresponds to the particle number of BSs~\cite{Jetzer:1989av}.

For a static spherically symmetric spacetime, we adopt the following form of the metric:
\begin{equation}
\mathrm{d}s^2=-\mathrm{e}^{2F_0}\mathrm{d}t^2+\mathrm{e}^{2F_1}\mathrm{d}r^2+r^2\left(\mathrm{d}\theta^2+\sin^2\theta\mathrm{d}\varphi^2\right).\label{eq:lineelement}
\end{equation}
 The metric component $g_{rr}$ determines the radial mass function $m(r)$~\cite{Misner:1964je}:
\begin{equation}
    1/g_{rr}= e^{-2F_1}=1-\frac{2Gm(r)}{r}.
\end{equation}
In the limit $r\to\infty$, the ADM mass of the BSs is given by $M=m(\infty)$.

For the scalar field, we adopt the following harmonic ansatz:
\begin{equation}
\Phi=\phi(r)\mathrm{e}^{\mathrm{i}\omega t},
\end{equation}
where $\omega$ is a real constant representing the frequency of the scalar field, and $\phi(r)$ is a real radial function. With the metric and scalar ansatzes, the Noether charge $Q$ can be expressed as
\begin{equation}
Q = \int_{\Sigma} \sqrt{-g}  J^t \mathrm{d}r \mathrm{d}\theta \mathrm{d}\varphi = 8\pi \omega\int_{0}^{\infty}
r^{2}e^{F_{1}(r)-F_{0}(r)}\phi(r)^{2}\mathrm{d}r.
\end{equation}
We adopt the purely timelike ansatz for the VEV of the vector field $b_{\mu}=(B(r),0,0,0)$, with $B(r)$ a radial function~\cite{Xu:2022frb}. Substituting the metric, vector, and scalar ansatzes into the field equations \eqref{eq:Einstein_Eq}, \eqref{eq:KG_Eq} and \eqref{eq:Vector}, and combining the resulting equations appropriately, we obtain four independent ordinary differential equations (ODEs):
\begin{align}
F_1'
&=\frac{r}{2+4\kappa\xi(\xi-1)\mathrm{e}^{-2F_0}B^2}
\Bigg\{\frac{1-\mathrm{e}^{2F_1}}{r^2}
+\kappa \mathrm{e}^{2F_1}(\omega^2\mathrm{e}^{-2F_0}+\mu^2)\phi^2
+\kappa\phi'^2
\nonumber\\
&\quad+\kappa \mathrm{e}^{-2F_0}\left[
\left(\frac12-2\xi\right)B'^2
+6\xi BB'F_0'-6\xi B^2F_0'^2
+\frac{4\xi(1-\xi)}r B^2F_0'\right]
\nonumber\\
&\quad+4\kappa^2\xi(1-\xi)\mathrm{e}^{-2F_0}B^2
\Bigg[\mathrm{e}^{2F_1}(\omega^2\mathrm{e}^{-2F_0}-\mu^2)\phi^2
-\phi'^2
\nonumber\\
&\qquad+\mathrm{e}^{-2F_0}\left(
\frac12 B'^2-2\xi BB'F_0'
+2\xi B^2F_0'^2\right)\Bigg]\Bigg\},
\label{eq:ode-lambda}\\
F_0''
&=\left(F_0'+\frac1r\right)(F_1'-F_0')
+\kappa \mathrm{e}^{2F_1}(\omega^2\mathrm{e}^{-2F_0}-\mu^2)\phi^2
-\kappa\phi'^2
\nonumber\\
&\quad+\kappa \mathrm{e}^{-2F_0}\left(
\frac12 B'^2-2\xi BB'F_0'
+2\xi B^2F_0'^2\right),
\label{eq:ode-nu}\\
B''
&=\left(F_0'+F_1'-\frac2r\right)B'
+\frac{2\xi B}{r}(F_0'+F_1')
\nonumber\\
&\quad+2\kappa\xi B\Bigg[
\mathrm{e}^{2F_1}(\omega^2e^{-2F_0}-\mu^2)\phi^2-\phi'^2
+\mathrm{e}^{-2F_0}\left(
\frac12 B'^2-2\xi BB'F_0'
+2\xi B^2F_0'^2\right)\Bigg],
\label{eq:ode-vector}\\
\phi''
&=\left(F_1'-F_0'-\frac2r\right)\phi'
+\mathrm{e}^{2F_1}(\mu^2-\omega^2\mathrm{e}^{-2F_0})\phi,
\label{eq:ode-scalar}
\end{align}
where a prime denotes differentiation with respect to the radial coordinate $r$. When we set the vector field function $B(r)\equiv 0$, Eqs.~(\ref{eq:ode-lambda})--(\ref{eq:ode-scalar}) reduce to those describing mini BSs in GR.

To solve these ODEs, appropriate boundary conditions must be imposed on each unknown function. At the origin ($r \to 0$), from the regularity of the solutions and the analysis of the approximate behavior of the equations near the origin, we have:
\begin{equation}
F_0^\prime(0) = 0, \quad F_1(0)=0,\quad B^\prime(0)=0,\quad \phi^\prime(0) = 0.
\end{equation}

At infinity ($r\to\infty$), considering the assumption of asymptotic flatness of the solution, we impose:
\begin{equation}
F_0(\infty) = 0, \quad F_1(\infty) = 0, \quad \phi(\infty) = 0.
\end{equation}
Moreover, we require the vector field to approach a real constant
$b$ at spatial infinity, i.e., $B(\infty)= b$. Owing to the invariance of the field equations under $B_\mu\rightarrow-B_\mu$, we restrict our analysis to $b\geq0$ without loss of generality.

\section{NUMERICAL RESULTS}\label{sec: results}

 For numerical convenience, we adopt the following scaling transformation to make the variables dimensionless:
\begin{align}
&r \to \frac{r}{\mu}, 
 \quad \omega \to \mu {\omega},
 \quad m \to \frac{m}{G\mu},
 \\ &\phi \to \frac{\phi}{\sqrt{4\pi G}},\quad B\ \longrightarrow\ \frac{B}{\sqrt{4\pi G}},\quad M \to \frac{M}{G\mu},\quad Q \to \frac{Q}{G\mu^2}.
 \end{align}
This scaling transformation is equivalent to setting $4\pi G=\mu=1$ in the numerical calculations. Consequently, only three input parameters remain, namely $\omega$, $\xi$ and $b$. To enable numerical computations over the entire space, we introduce a new coordinate $x=\frac{r}{r+1}$. After obtaining the numerical solution, we can use the inverse transformation $r=\frac{x}{1-x}$ to replace the $x$ coordinates with the $r$ coordinates. 

The finite element method is used to numerically solve the system of ODEs~
\eqref{eq:ode-lambda}--\eqref{eq:ode-scalar}, with $1000$ grid points distributed over the integration interval $[0, 1]$. We use the Newton–Raphson method as the iterative scheme. The relative tolerance is required to be below $10^{-5}$ to ensure the accuracy of the computed results. The corresponding convergence test is presented in Appendix~\ref{apA}. For a comprehensive discussion and comparison of numerical methods used to construct boson star solutions, see Ref.~\cite{Gervalle:2026let}.

\subsection{The $b>0$ case}

We first investigate boson star solutions with a positive asymptotic vector field, taking $b=1$ as an illustrative example.

	\begin{figure}[!htbp]
		\centering		
		\subfigure{  
			\includegraphics[width=7.5cm]{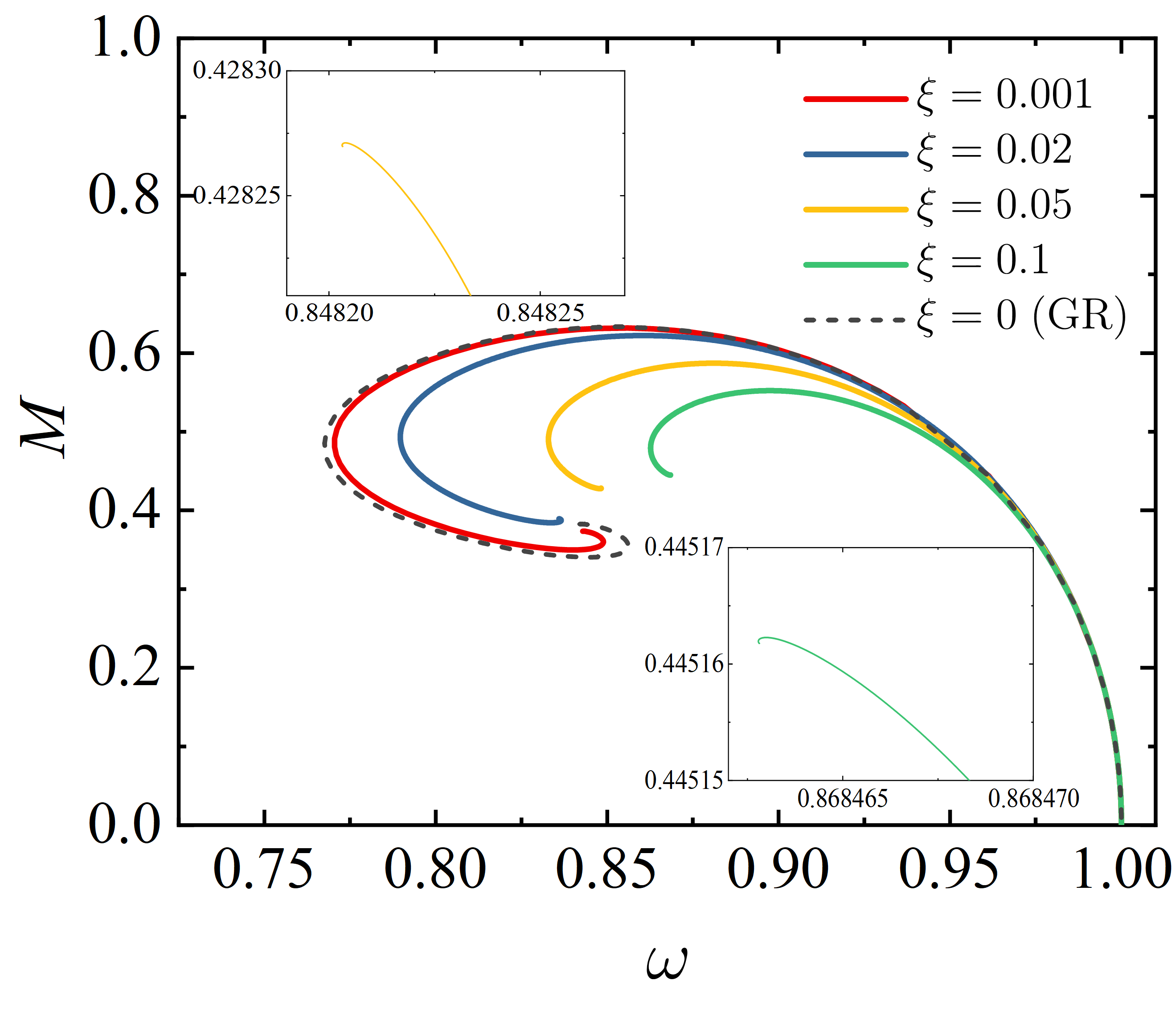}
		}
		\subfigure{
			\includegraphics[width=7.5cm]{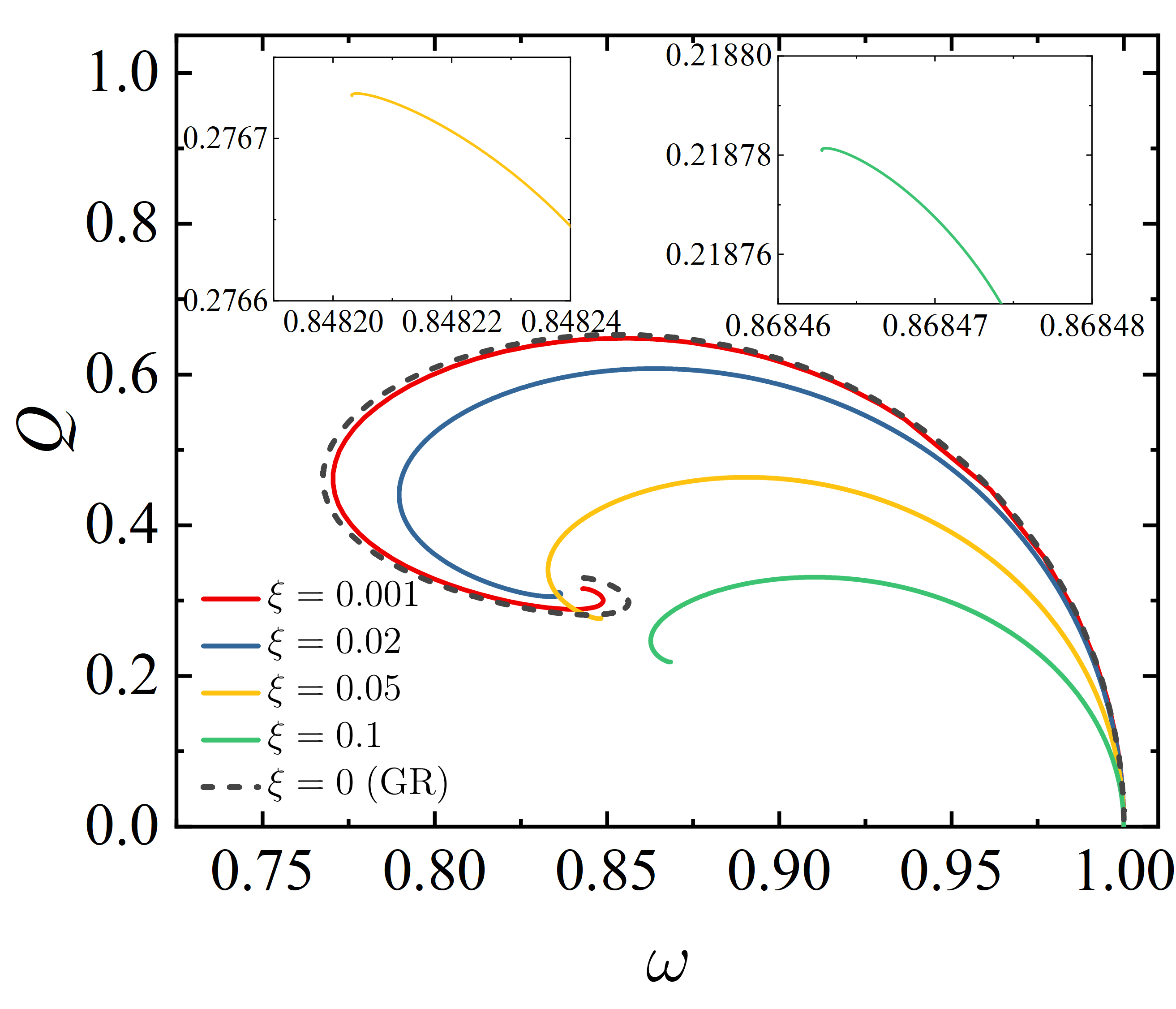}
   		} 	
		\subfigure{  
			\includegraphics[width=7.5cm]{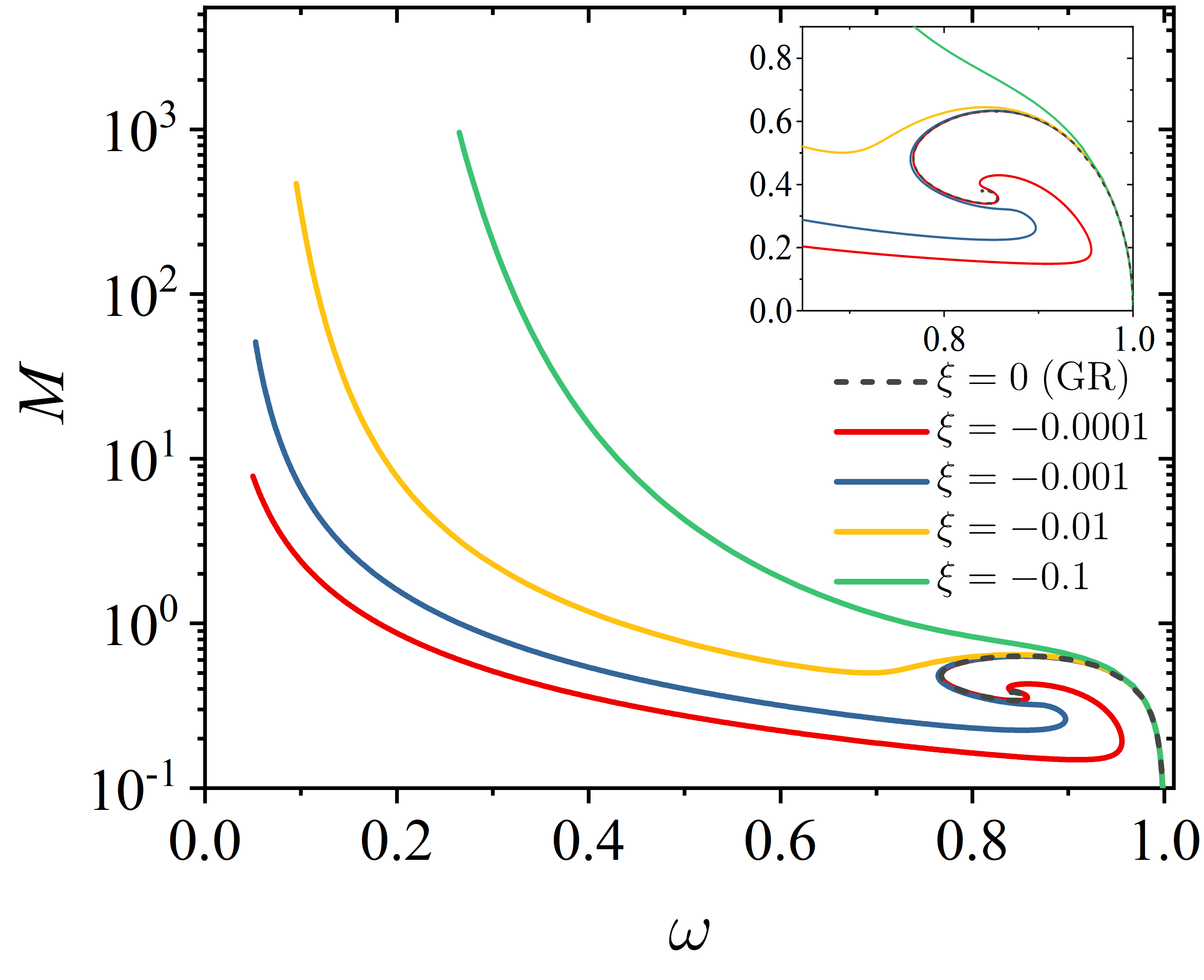}
		}
		\subfigure{
			\includegraphics[width=7.5cm]{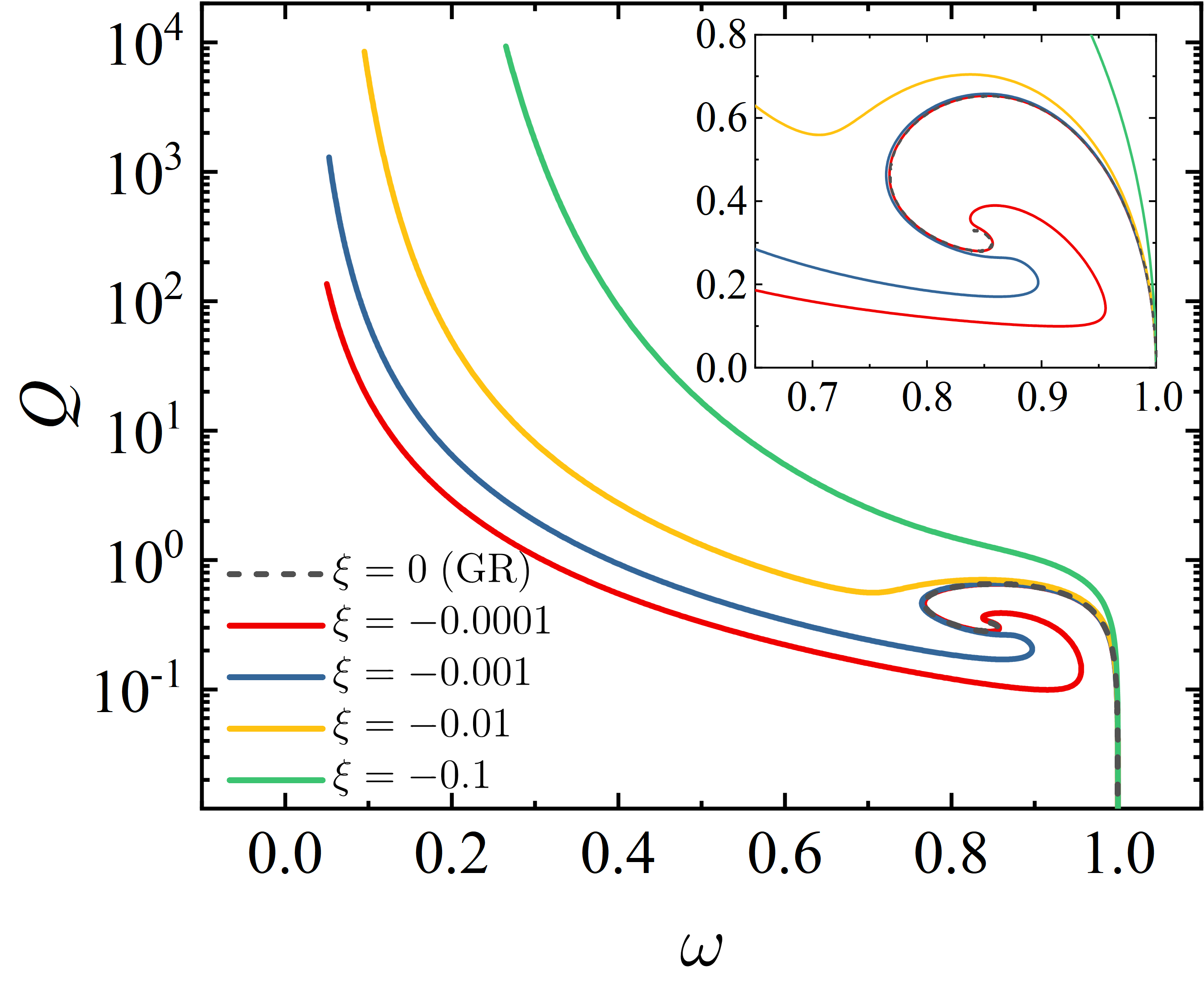}
   		} 	
		\caption{The ADM mass $M$ (left) and Noether charge $Q$ (right) of the BSs with $b=1$ versus the frequency $\omega$ for different values of the coupling parameter $\xi$. The insets in the top panels show the end of the third branch and the beginning of the fourth branch, and the gray dashed curves denote the GR case.}
    	    \label{fig:MQNb}		
		\end{figure}


Fig.~\ref{fig:MQNb} shows the ADM mass $M$ and particle number $Q$ of BSs as functions of the scalar-field frequency $\omega$. The top and bottom panels correspond to positive and negative values of the coupling parameter $\xi$, respectively, while the gray dashed curves represent BSs in GR. These curves start from $M = 0$ ($Q = 0$) for $\omega = 1$, in which limit the fields become very dilute and the
solution trivializes. For $\xi>0$, as shown in the top panels of this figure, the $M(\omega)$ and $Q(\omega)$ curves display a spiral-like structure similar to that of BSs in GR~\cite{Kaup:1968zz}. Starting from the dilute limit $\omega\to1$, where both $M$ and $Q$ almost vanish, the mass and particle number first increase to their respective maxima and then decrease as the frequency decreases. This first branch extends to the minimum frequency, where the curves bend back and a second branch emerges. Continuing the calculation along the spiral will reveal further back-bending and additional branches\footnote{Numerical calculations generally become more challenging for higher branches, requiring greater resolution and accuracy to control the errors.}. Such spirals have been conjectured to approach a critical singular solution at their center~\cite{Herdeiro:2017fhv,Herdeiro:2019mbz}. In fact, many BSs in GR also exhibit a similar structure in their $M(\omega)$ and $Q(\omega)$ curves (see Refs.~\cite{Kleihaus:2005me,Kleihaus:2007vk,Herdeiro:2017fhv, Alcubierre:2018ahf,Herdeiro:2019mbz,Delgado:2020udb,Herdeiro:2020kvf, Herdeiro:2020jzx} for examples).

	\begin{figure}[!htbp]
		\begin{center}
		\subfigure{ 
			\includegraphics[width=7.5cm]{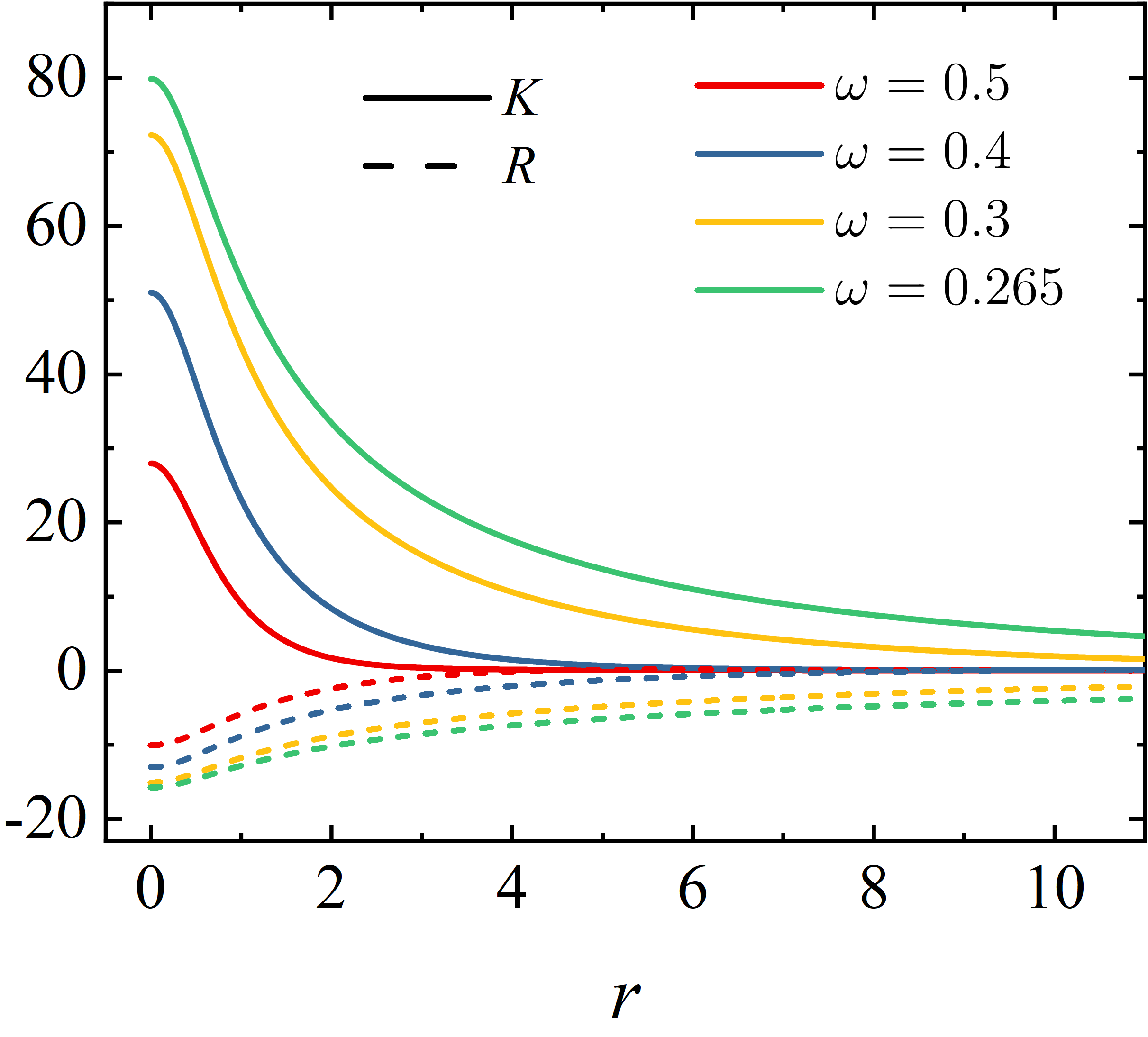}
		}	 
        
  		\end{center}	
		\caption{The Kretschmann scalar $K$ (solid line) and the Ricci scalar $R$ (dashed line) as functions of the coordinate $r$ for different values of the frequency $\omega$, computed with $b=1$ and $\xi=-0.1$.}
	\label{fig:Kr}	
		\end{figure}

However, the curves for negative coupling parameters exhibit markedly different features. Specifically, for small $|\xi|$, starting from $\omega=1$, the curves initially spiral inward in a manner similar to those in GR, but subsequently turn outward and eventually extend to lower frequencies. Along the last branch, both the mass and particle number increase monotonically as the frequency decreases. As $|\xi|$ increases, the local spiral-like structure gradually disappears, and only a single branch remains. It should be noted that as the frequency decreases, the functions, especially the metric functions, vary more sharply, and the numerical errors become larger, causing our solver to fail to converge at frequencies below the leftmost points shown in Fig.~\ref{fig:MQNb}. We suspect that the left endpoints of the curves in Fig.~\ref{fig:MQNb} do not correspond to the minimum frequencies of BSs in this model. The curves may approach a singular solution, as at the center of the spirals in GR. Nevertheless, due to limitations in numerical accuracy, we have not been able to follow the curves that far.

Although the mass and particle number can become very large, the Kretschmann scalar $K=R^{\mu\nu\rho\sigma}R_{\mu\nu\rho\sigma}$ and the Ricci scalar $R$ remain finite for these BSs. We take $\xi=-0.1$, for which only a single solution branch exists, as an illustrative example to present the radial profiles of $K$ and $R$ in Fig.~\ref{fig:Kr}. It can be seen that the maximum values of $|K|$ and $|R|$ increase as the frequency decreases. In other words, the more massive BSs considered here have larger maximum values of curvature.

\begin{figure}[!htbp]
		\centering		
		\subfigure{  
			\includegraphics[width=7.42cm]{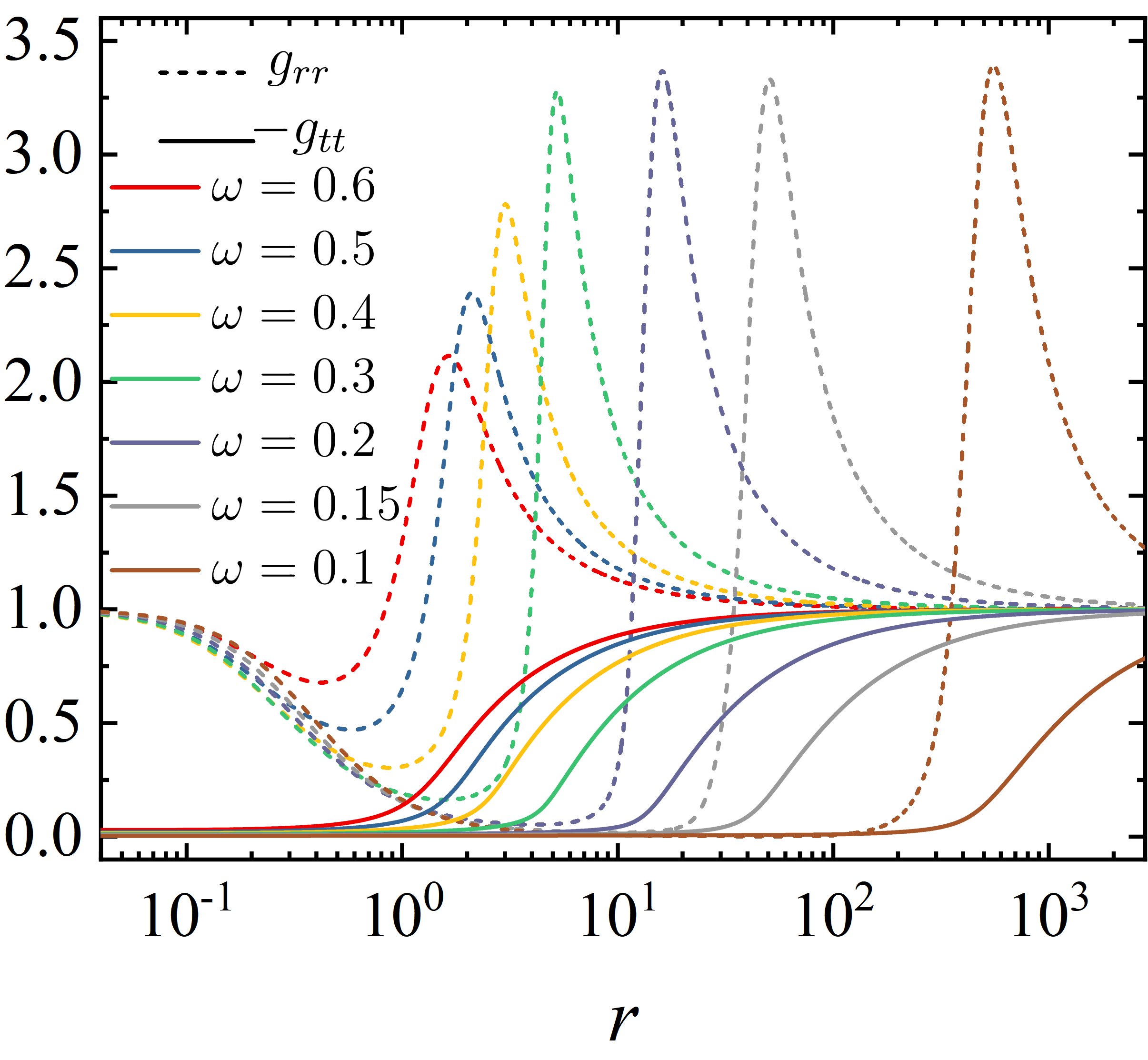}
		}
		\subfigure{
			\includegraphics[width=7.5cm]{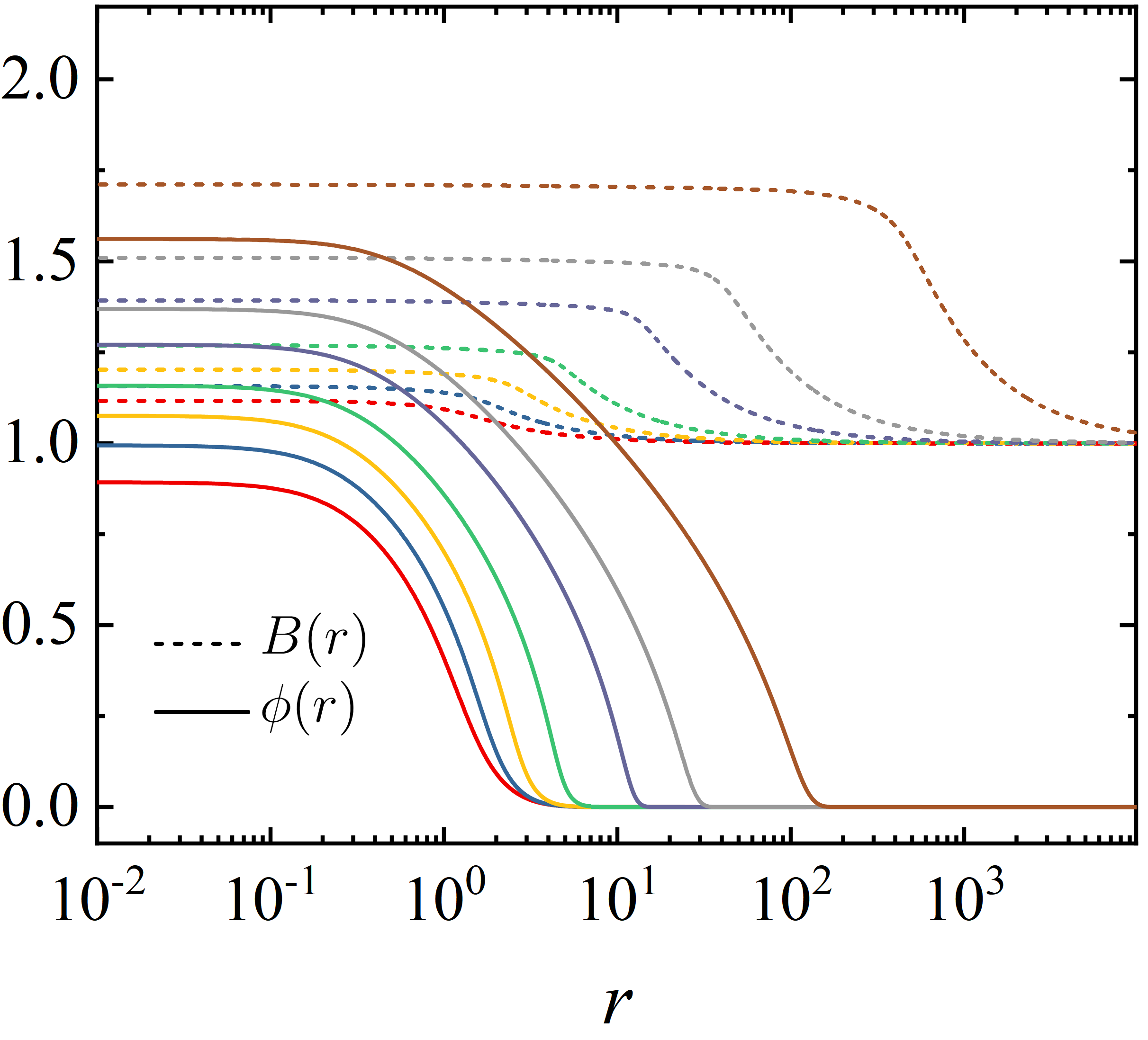}
   		} 		
		\caption{Left: The metric functions $g_{rr}$ (dashed lines) and $-g_{tt}$ (solid lines) for different values of the frequency $\omega$. Right: The corresponding vector field function $B(r)$ (dashed lines) and  scalar function $\phi(r)$ (solid lines).}
    	    \label{fig:PbNxFun}		
		\end{figure}

The left panel of Fig.~\ref{fig:PbNxFun} shows the radial profiles of the metric functions $-g_{tt}$ and $g_{rr}$ for BSs with $\xi=-0.01$. At lower frequencies, $-g_{tt}$ remains smaller and varies more slowly over a radial interval near the center, while $g_{rr}$ initially decreases outward from the center, remains small over a radial interval, and then increases again. Both metric functions $-g_{tt}$ and $g_{rr}$ can become very close to zero for the low-frequency BSs.

The corresponding radial profiles of the scalar field $\phi$ and the vector field $B$ are shown in the right panel of Fig.~\ref{fig:PbNxFun}. The scalar field decreases outward from the center and approaches zero at large radii, whereas the vector field gradually approaches its nonzero asymptotic value $b=1$. As the frequency decreases, the profile of the scalar field becomes more extended, while the central values of $\phi(r)$ and $B(r)$ increase.

	\begin{figure}[!htbp]
		\centering		
		\subfigure{  
			\includegraphics[width=7.5cm]{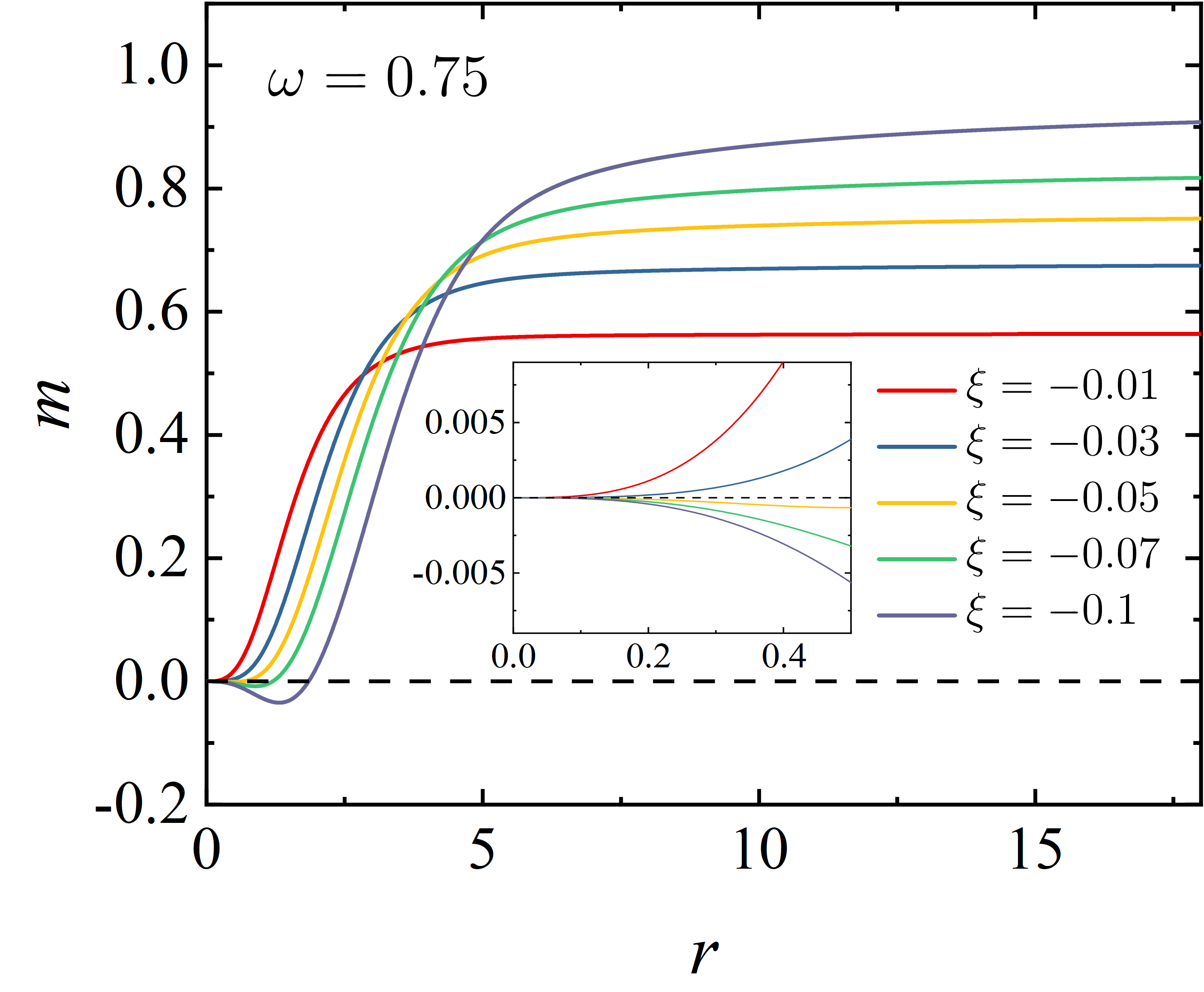}
		}
		\subfigure{
			\includegraphics[width=7.5cm]{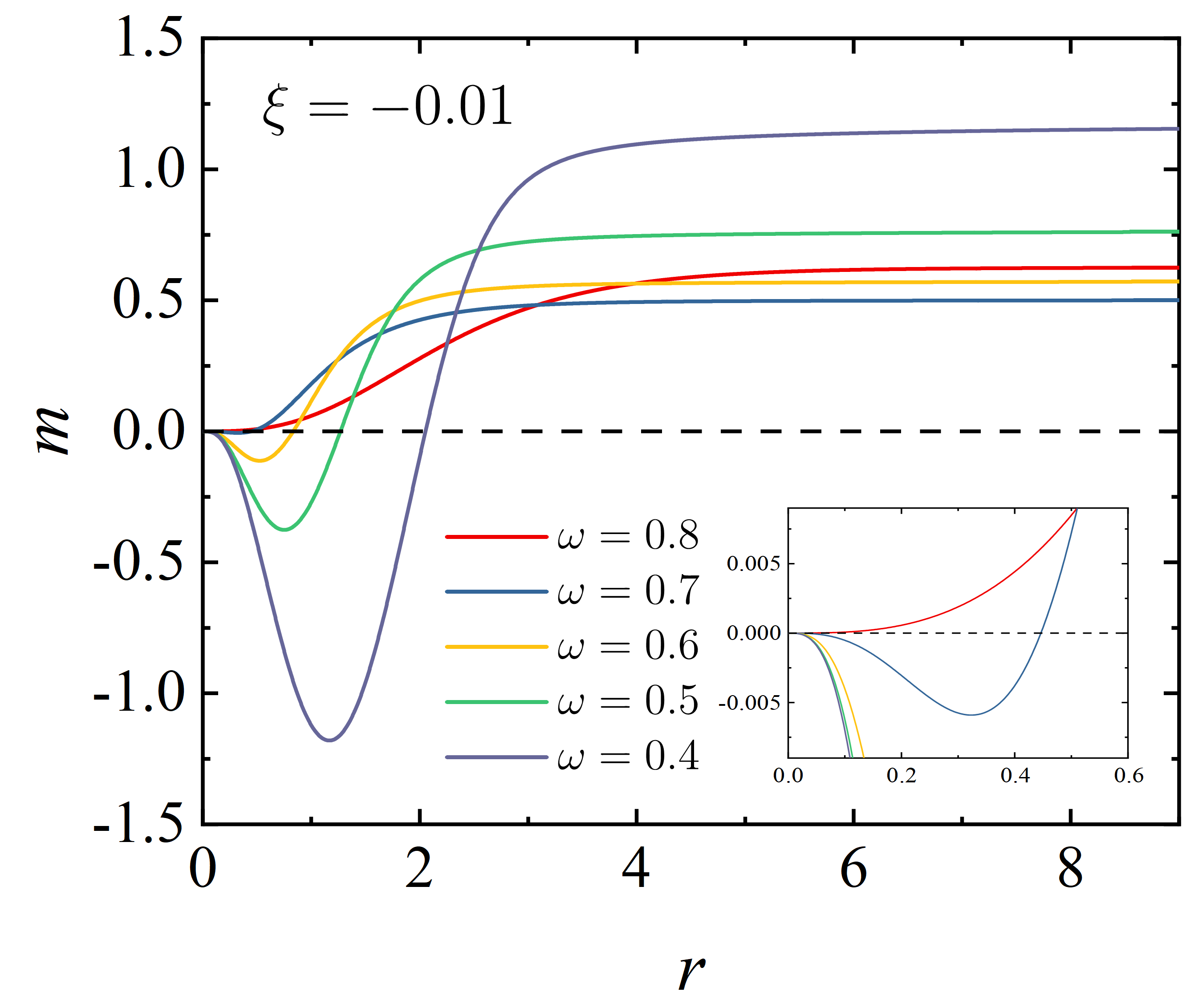}
   		} 		
		\caption{The profile of the mass function $m(r)$ for different values of the coupling parameter $\xi$ (left) and the frequency $\omega$ (right).}
    	    \label{fig:PbNxFunm}		
		\end{figure}


For some BSs with negative coupling, the mass function $m(r)$ can be negative over a finite radial interval extending outward from near the center, while the ADM mass $M$ remains positive. As shown in Fig.~\ref{fig:PbNxFunm}, the region with $m(r)<0$ expands as the frequency decreases or the coupling parameter $\xi$ becomes more negative. The phenomenon of negative $m(r)$ in some region has also been reported for neutron stars in the framework of bumblebee gravity, and interpreted as a repulsive contribution of the vector field to the gravitational interaction~\cite{Ji:2024aeg}.

For the BSs studied in this work, the mass $M$ can greatly exceed the maximum mass of mini BSs in GR. However, the radial profiles of the scalar and vector fields suggest that these BSs may also have larger radial extents. Therefore, an increase in the total mass does not necessarily imply higher compactness.

To investigate this, we first clarify the definition of the compactness of a BS. Unlike BHs or neutron stars, BSs do not have a definite surface. Therefore, it is customary to use the effective radius $R_{99}$ enclosing $99\%$ of the total mass $M$, with $M_{99}$ denoting the mass enclosed within this radius, and define the compactness as $C=M_{99}/R_{99}$.

	\begin{figure}[!htbp]
		\begin{center}
		\subfigure{ 
			\includegraphics[width=7.5cm, angle =0]{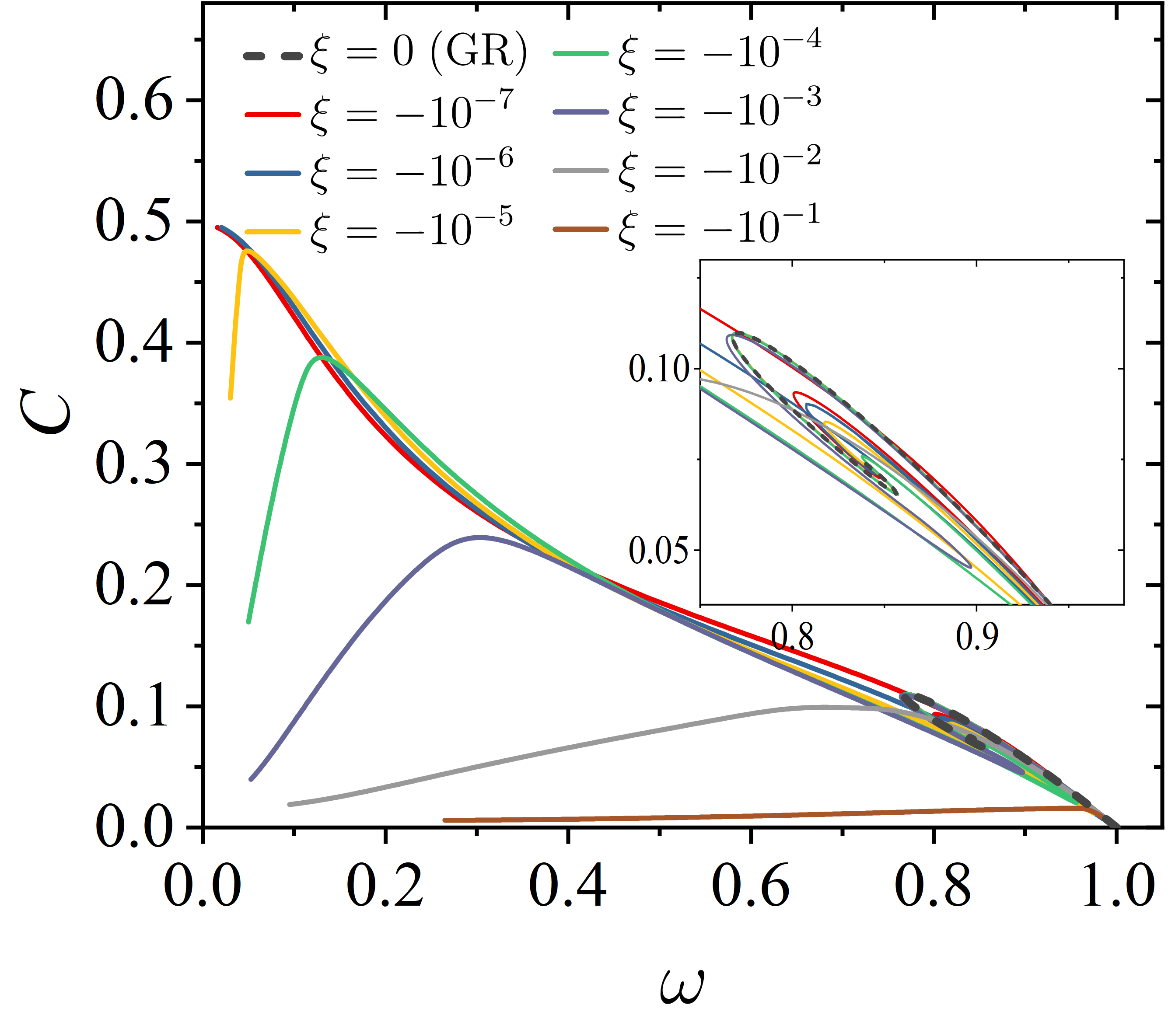}
			\label{fig:PbNxC}
		}	 
  		\subfigure{  
			\includegraphics[width=7.8cm, angle =0]{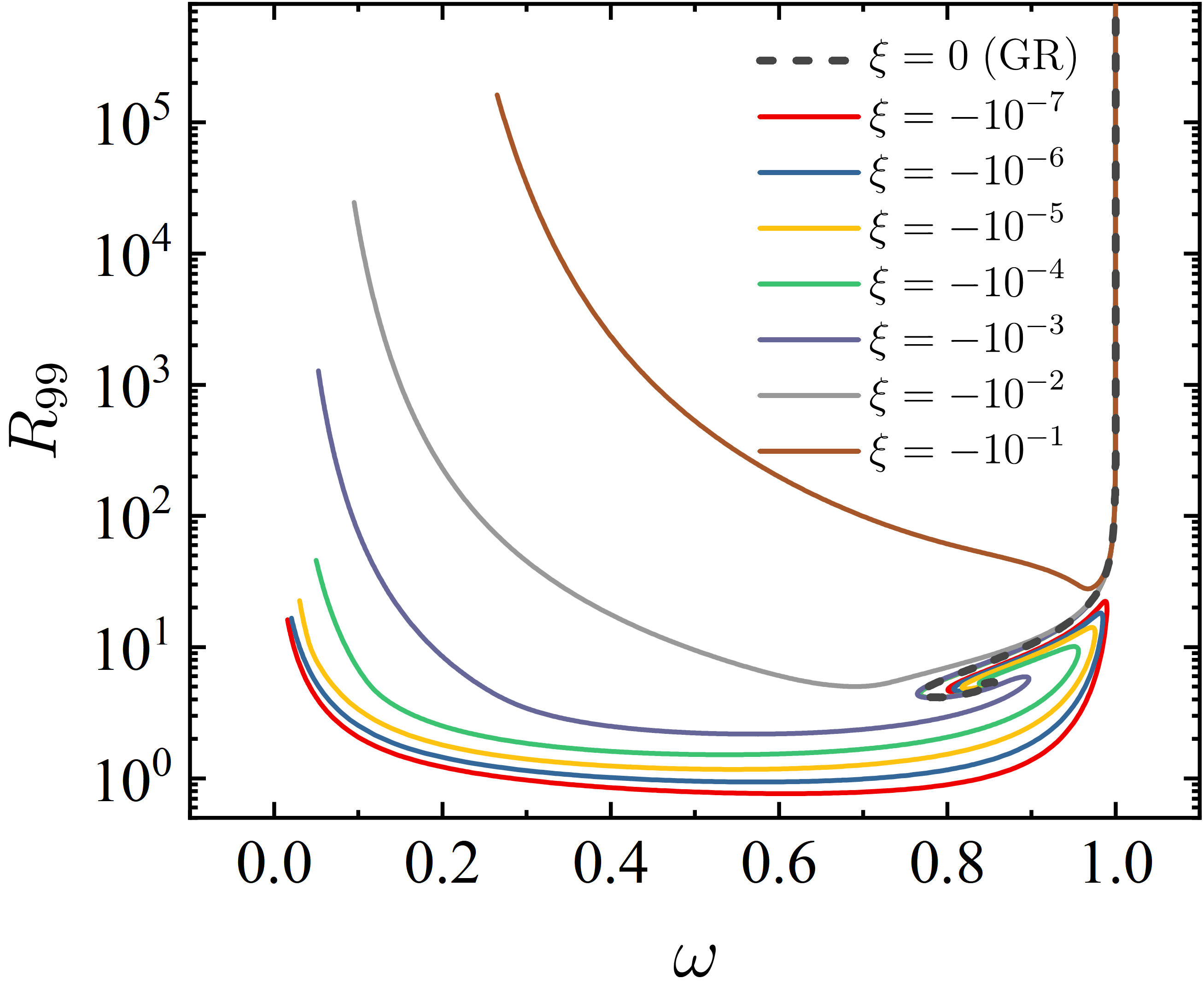}
			\label{fig:PbNxR}
		}	
		\subfigure{ 
			\includegraphics[width=7.5cm, angle =0]{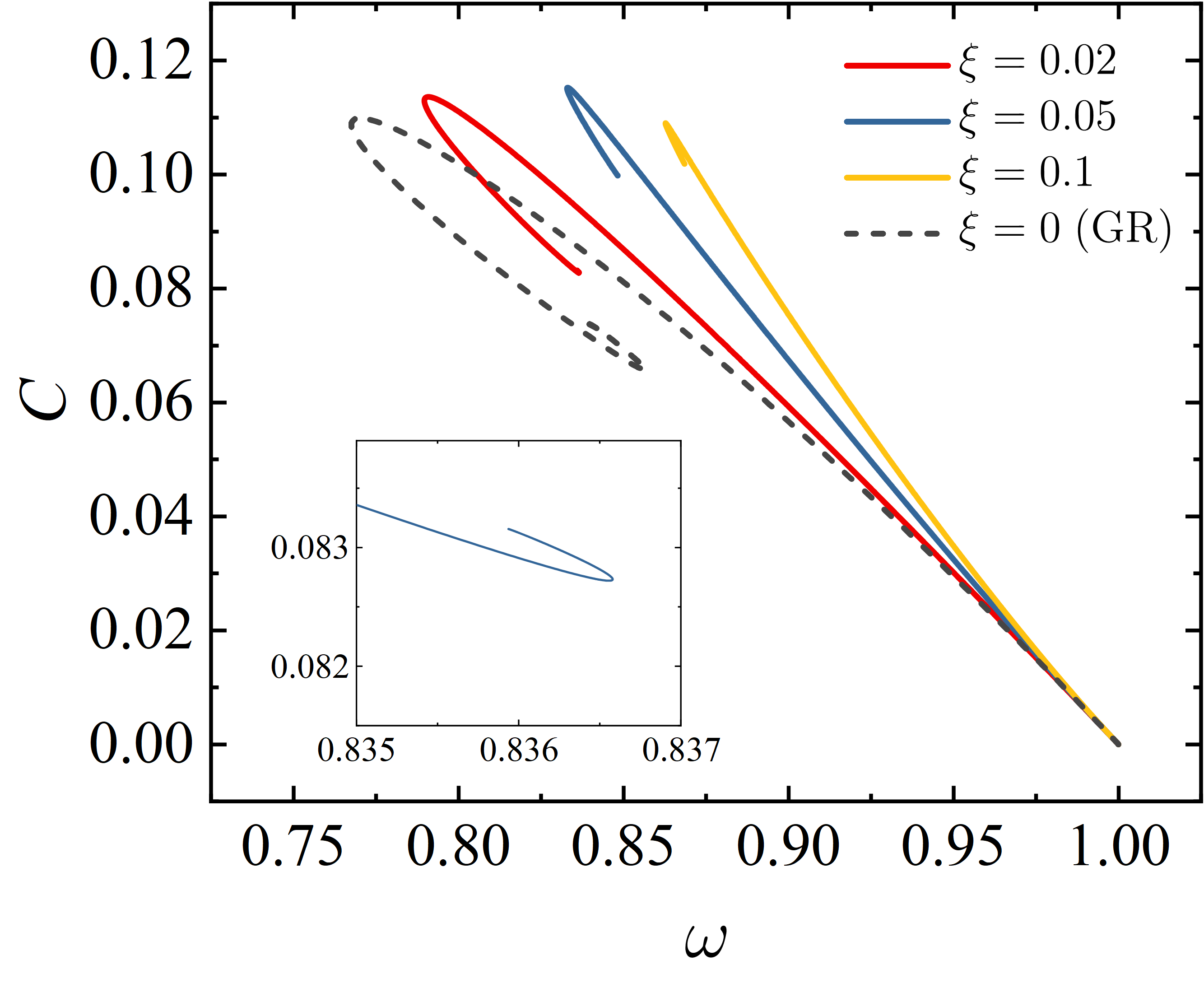}
			\label{fig:PbPxC}
		}	 
  		\subfigure{  
			\includegraphics[width=7.5cm, angle =0]{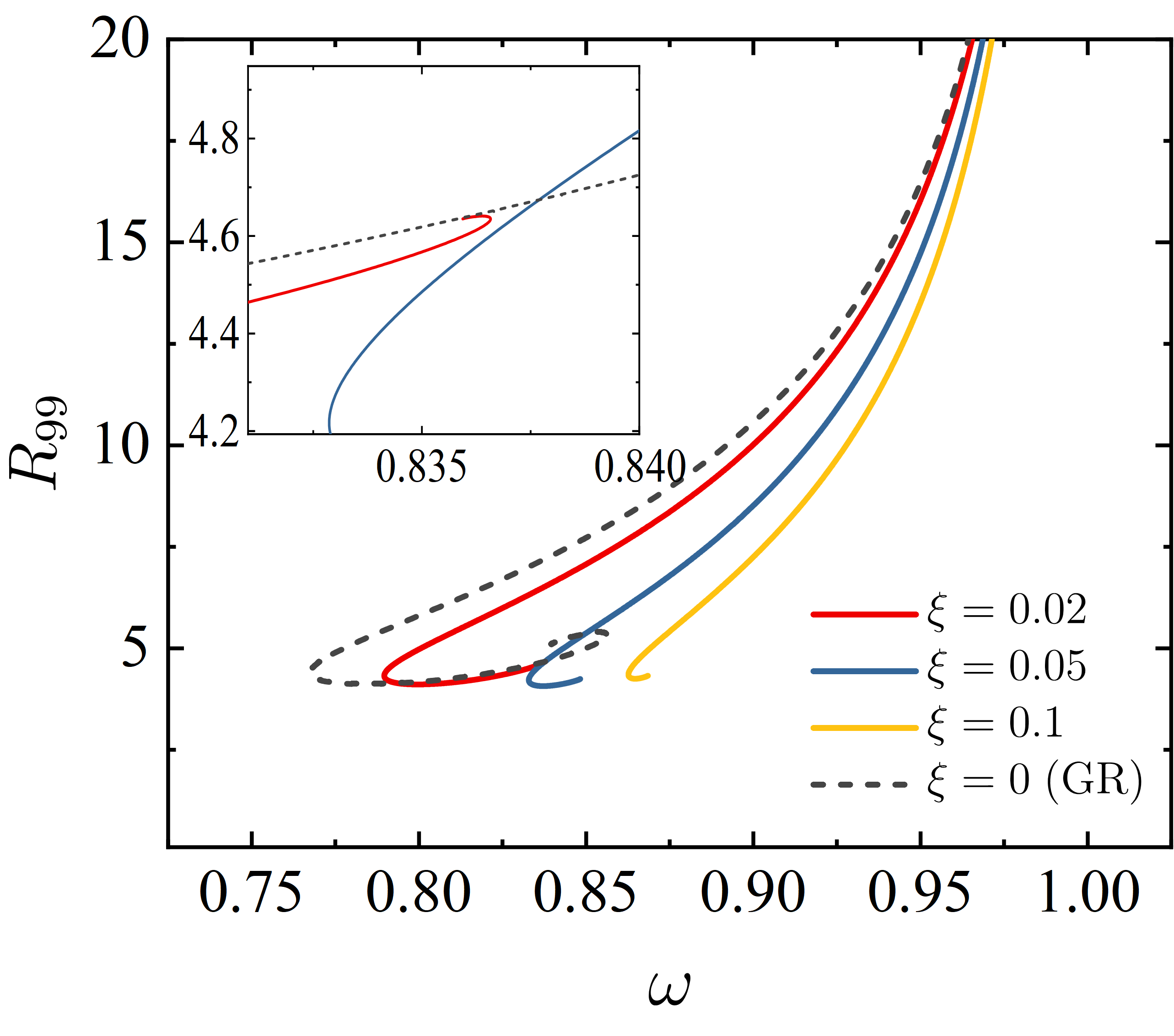}
			\label{fig:PbPxC}
		}	
  		\end{center}	
		\caption{The compactness $C$ and effective radius $R_{99}$ of BSs for the case of $b=1$. The top and bottom panels correspond to negative and positive values of the coupling  parameter $\xi$, respectively.}
	\label{fig:compact}	
		\end{figure}

As an illustrative example, Fig.~\ref{fig:compact} shows the compactness $C$ (left panels) and the effective radius $R_{99}$ (right panels) of BSs as functions of the scalar-field frequency $\omega$ for $b=1$. The top and bottom panels correspond to negative and positive values of the coupling parameter $\xi$, respectively. As shown in the top panels of this figure, for $\xi<0$ and large $|\xi|$, the most massive BSs are not the most compact: at low frequencies, despite their large masses, these BSs have lower compactness because their effective radii $R_{99}$ increase more rapidly than their masses. For small $|\xi|$ ($|\xi|=10^{-6}$ and $10^{-7}$), the maximum compactness is attained at the minimum frequency shown in Fig.~\ref{fig:compact}. Since the most massive solution also occurs at the minimum frequency, the most compact BS in this case appears to be the most massive one. However, as mentioned above, the left endpoints of the curves in Fig.~\ref{fig:compact} may not correspond to the minimum frequencies of BSs. Therefore, there is also the possibility that, if these solutions can be continued to sufficiently low frequencies, their compactness might eventually decrease, similar to the case of larger $|\xi|$, where the most compact solution is not the most massive. 

Furthermore, for the negative values of $\xi$ considered here, the maximum compactness increases as $|\xi|$ decreases, reaching $C\simeq0.495$ for $\xi=-10^{-6}$ and $\xi=-10^{-7}$, which is close to the compactness of a Schwarzschild black hole and is substantially larger than that of mini BSs in GR. This value can also exceed the compactness of various highly compact, spherically symmetric BSs in GR~\cite{Cardoso:2021ehg}, such as ultracompact solitonic boson stars ($C \sim 0.3$)~\cite{Friedberg:1986tq,Boskovic:2021nfs,Collodel:2022jly}, massive BSs with quartic self-interaction~\cite{Colpi:1986ye,Amaro-Seoane:2010pks}, and axion BSs~\cite{Guerra:2019srj}. By contrast, as shown in the bottom panels of Fig.~\ref{fig:compact}, for $\xi>0$, the maximum compactness remains close to that of mini BSs in GR. At a fixed frequency, the effective radii are comparable to those of BSs in GR and generally decrease as $\xi$ increases.

	\begin{figure}[!htbp]
		\begin{center}
		\subfigure{ 
			\includegraphics[width=7.5cm, angle =0]{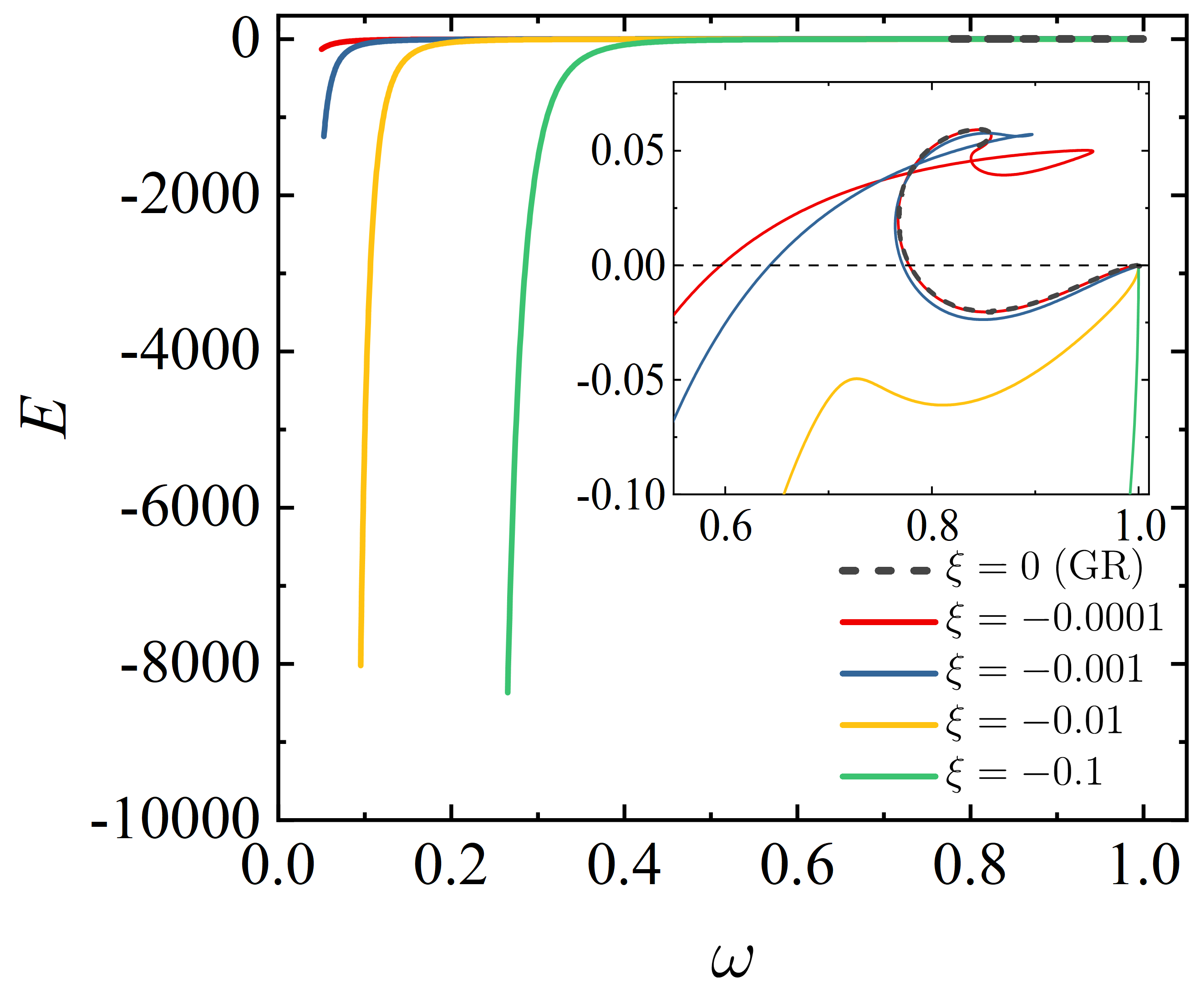}
		}	 
		\subfigure{ 
			\includegraphics[width=7.5cm, angle =0]{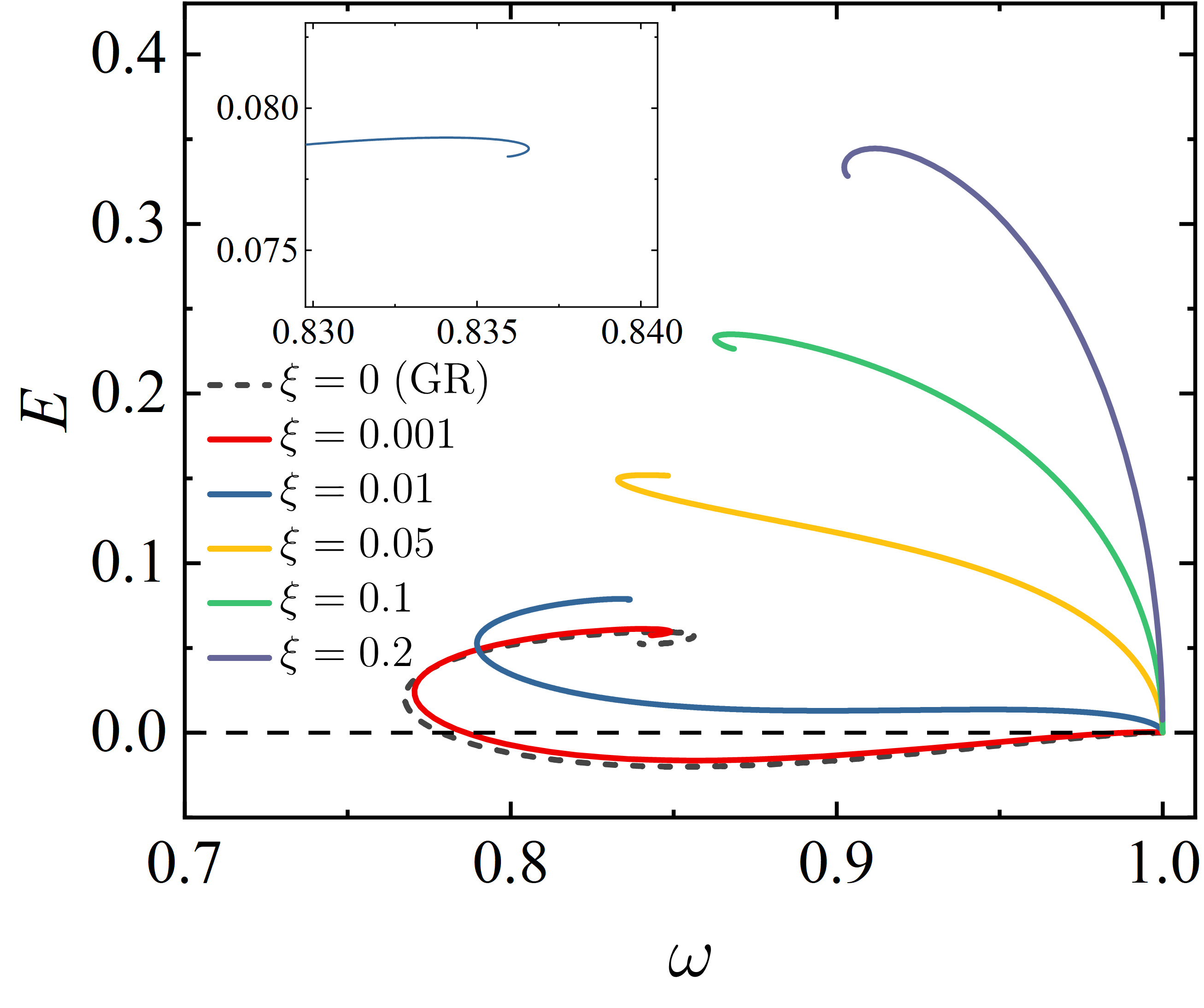}
		}	
  		\end{center}	
		\caption{The binding energy versus the frequency $\omega$ for negative (left) and positive (right) values of the coupling parameter $\xi$, computed with $b=1$.}
	\label{fig:E}	
		\end{figure}

The binding energy $E=M-\mu Q$ serves as a criterion for the stability of BSs~\cite{Kusmartsev:1990cr}. It gives the energy change when $Q$ free bosons at spatial infinity form the BS. A negative value indicates that energy is released during assembly and that the configuration is interpreted as gravitationally bound, whereas configurations with positive binding energy are interpreted as gravitationally unbound. Therefore, from the perspective of binding energy, a necessary condition for stability is $E<0$. Fig.~\ref{fig:E} shows the binding energy $E$ as a function of the scalar-field frequency $\omega$ for $b=1$ and different values of the coupling parameter $\xi$. 

The $E(\omega)$ curves also exhibit a clear dependence on the sign of the coupling parameter $\xi$. For $\xi<0$ with small $|\xi|$, the binding energy can still be positive over certain frequency intervals. However, for sufficiently large $|\xi|$, the binding energy remains negative throughout the frequency range. By contrast, for sufficiently large positive values of $\xi$, shown in the right panel of Fig.~\ref{fig:E}, the binding energy remains positive throughout the frequency range shown, indicating that these BSs are gravitationally unbound.

\subsection{The $b=0$ case}

	\begin{figure}[!htbp]
		\centering		
		\subfigure{  
			\includegraphics[width=7.5cm]{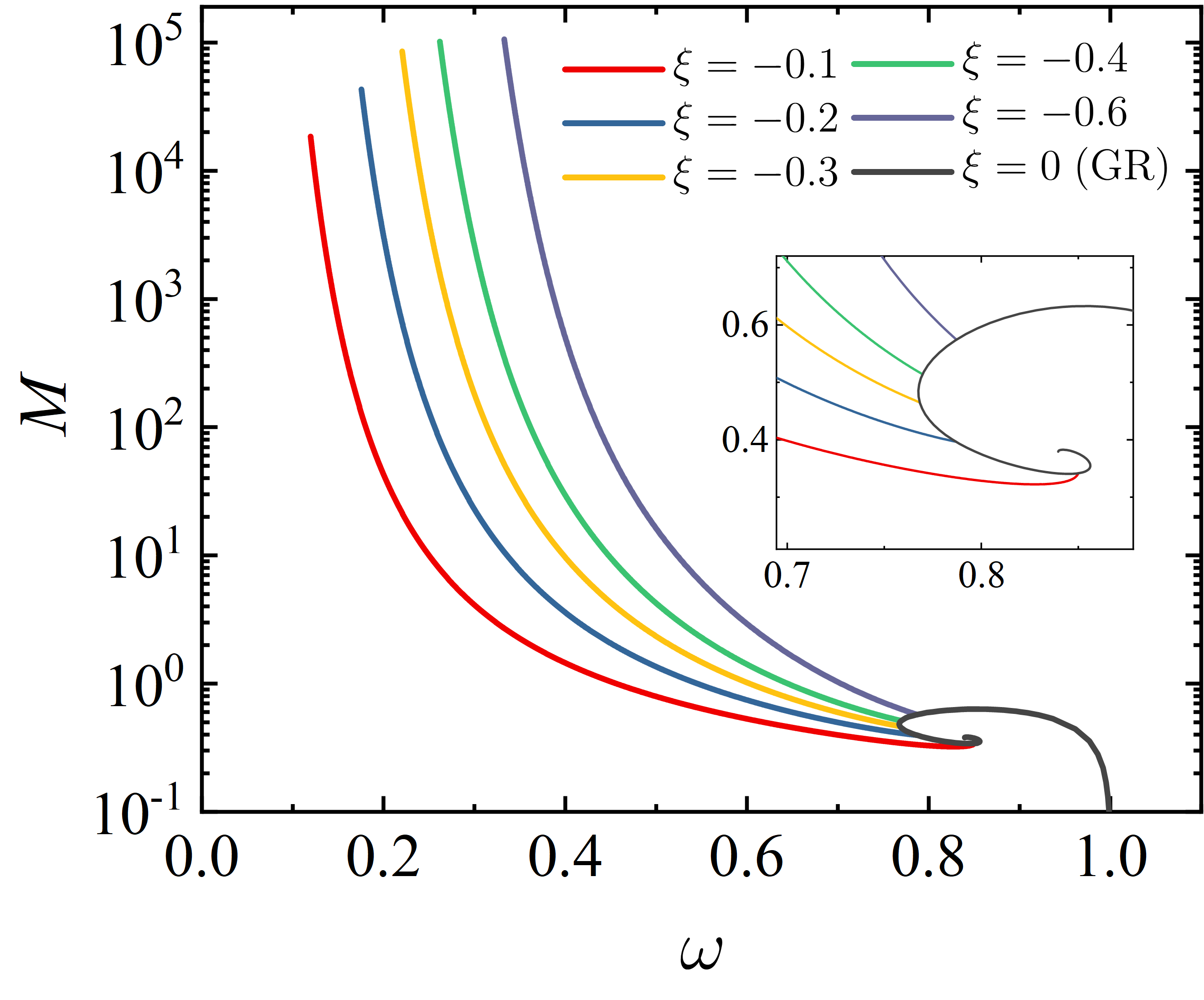}
		}
		\subfigure{
			\includegraphics[width=7.5cm]{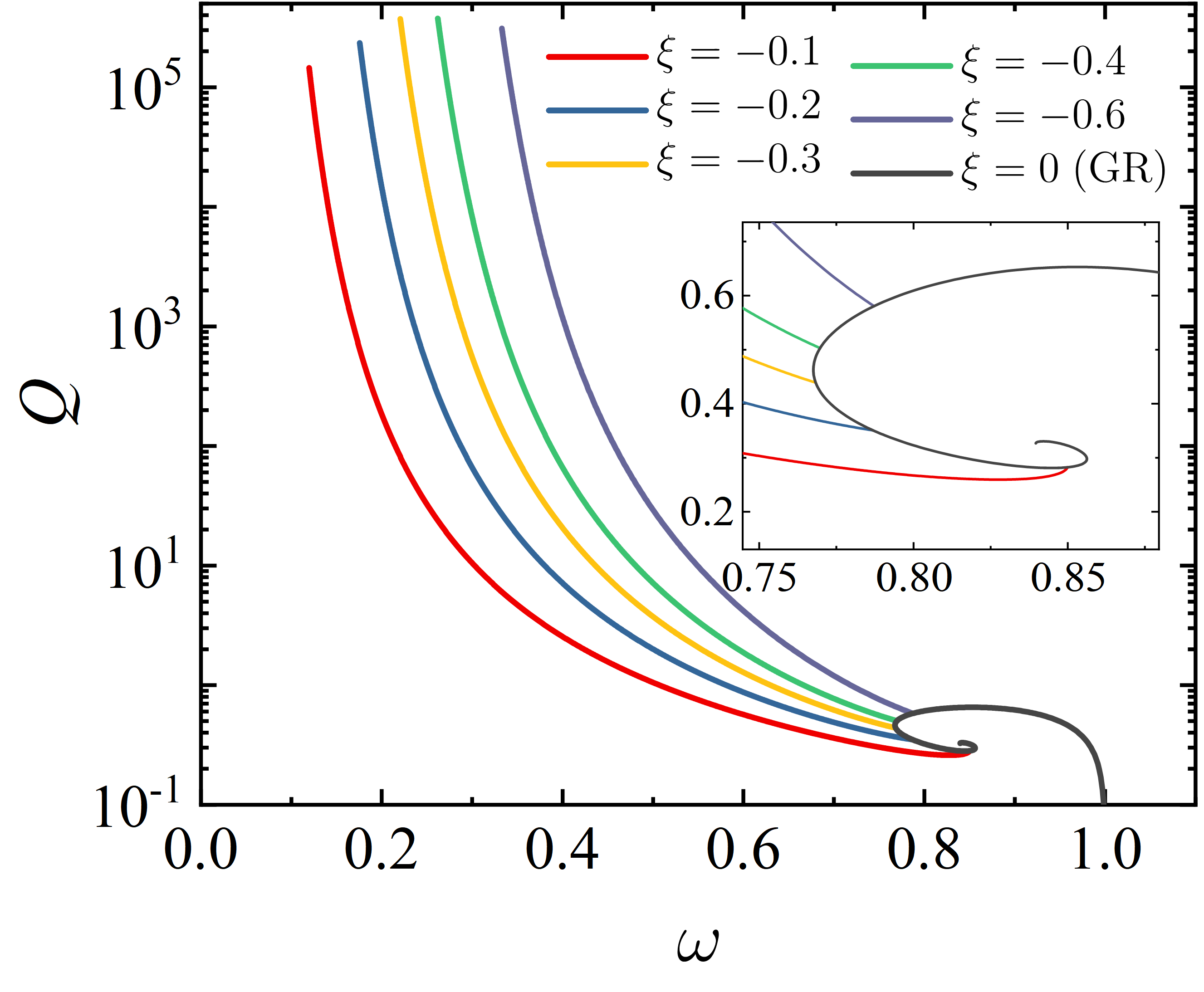}
   		} 	 	
		\caption{The ADM mass $M$ (left) and Noether charge $Q$ (right) of the BSs with $b=0$ versus the frequency $\omega$ for different values of the coupling parameter $\xi$.}
    	    \label{fig:ZbNxMQ}
        \end{figure}

For the case of $b=0$, we find BS solutions with a nontrivial vector field only for $\xi<0$. As shown in Fig.~\ref{fig:ZbNxMQ}, both the mass $M$ and particle number $Q$ increase monotonically as the frequency decreases, reaching values far above the maximum mass and particle number of mini BSs in GR (gray solid curves)\footnote{We emphasize that, similarly to the $b=1$ case, the functions of the solutions at the left endpoints of the curves in Fig.~\ref{fig:ZbNxMQ} still vary very sharply, resulting in large numerical errors that cause our numerical solver to fail. Likely, the solutions also can extend to lower frequencies.}. Unlike those for $b>0$, these curves do not start from the trivial solution at $\omega=1$. Instead, at their respective maximum frequencies, they join the GR boson-star curves at finite, nonzero values of the mass and particle number. As $|\xi|$ increases, these joining points move along the GR boson-star curves from higher branches toward the first branch (see the cases of $\xi=-0.4$ and $\xi=-0.6$).

\begin{figure}[!htbp]
		\begin{center}
        \subfigure{ 
			\includegraphics[width=7.5cm, angle =0]{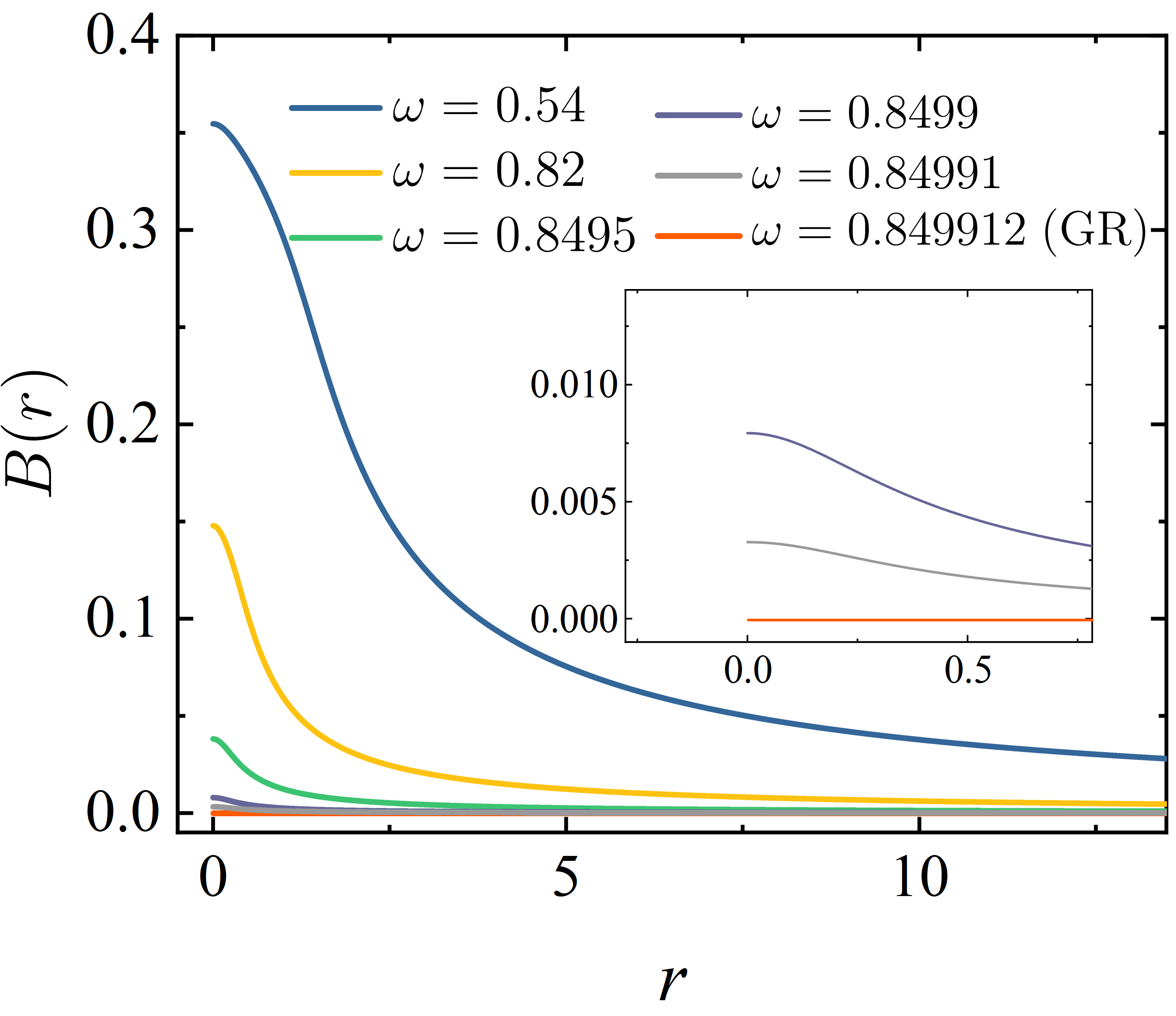}
			\label{fig:ZbNxFunB}
		}		 
        \subfigure{ 
			\includegraphics[width=7.5cm, angle =0]{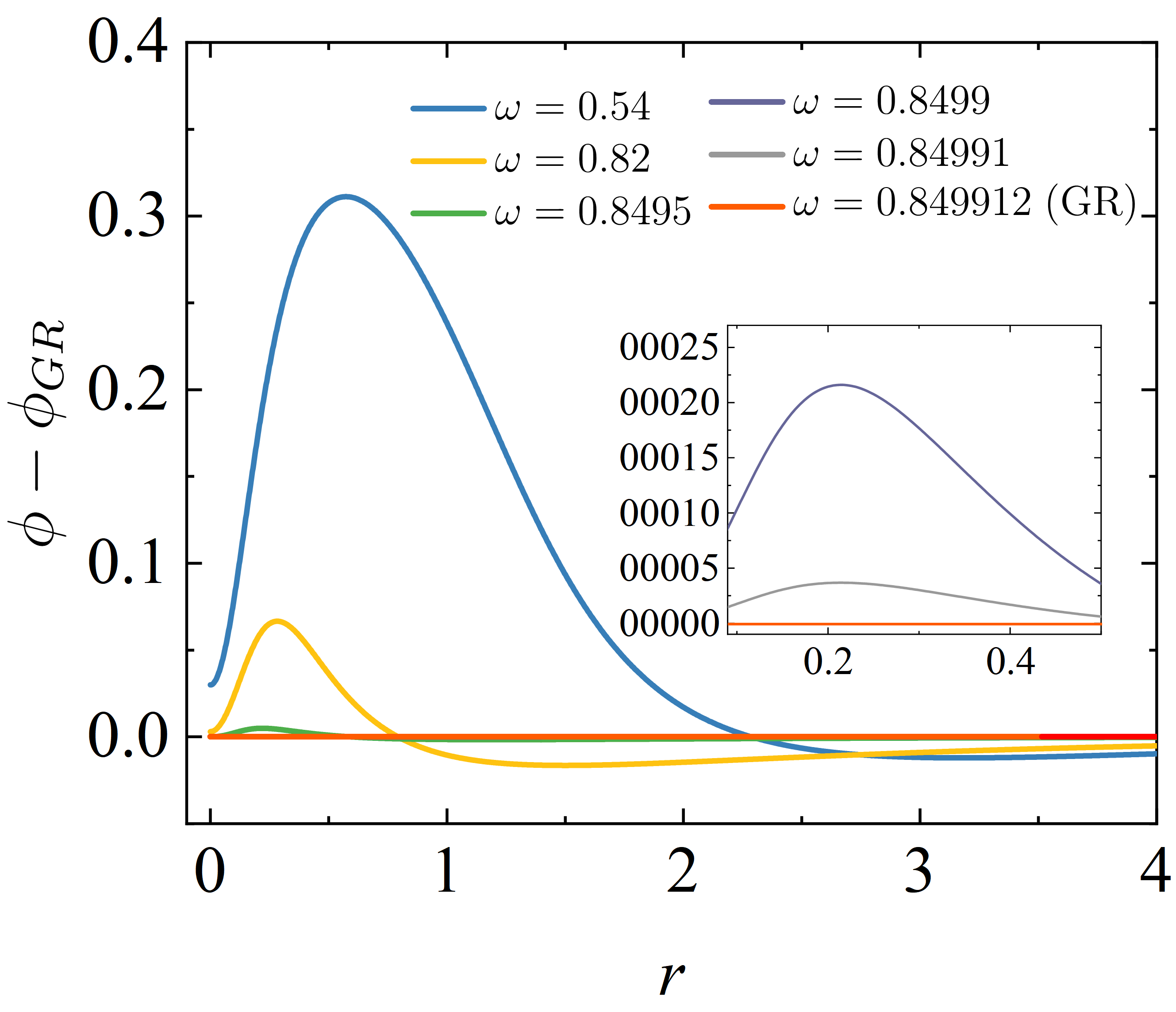}
			\label{fig:ZbNxFunDeltaPhi}
		}
  		\end{center}	
		\caption{The vector-field profile $B(r)$ (left) and the scalar-field difference $\phi(r)-\phi_{\mathrm{GR}}(r)$ (right) for BS solutions at several frequencies $\omega$, with $b=0$ and $\xi=-0.1$. Here, $\phi_{\mathrm{GR}}(r)$ is the scalar field function of the pure GR boson star with $\omega=0.849912$ (the point of junction in Fig.~\ref{fig:ZbNxMQ}) and serves as the reference for all curves.}
	\label{fig:ZbNxFun}	
		\end{figure}

To illustrate this behavior, in Fig.~\ref{fig:ZbNxFun}, we show the vector-field function $B(r)$ and the scalar-field difference $\phi(r)-\phi_{\mathrm{GR}}(r)$ for several frequencies, where $\phi(r)$ denotes the scalar field function of the BS with a nontrivial vector field, and $\phi_{\mathrm{GR}}(r)$ denotes that of the pure BS with $\omega=0.849912$ in GR. As the frequency approaches the maximum value of the solution with  the vector field ($\omega\approx0.849912$), the vector field gradually vanishes, while the scalar field approaches that of the GR solution.

\begin{figure}[!htbp]
		\begin{center}
		\subfigure{ 
			\includegraphics[width=7.5cm, angle =0]{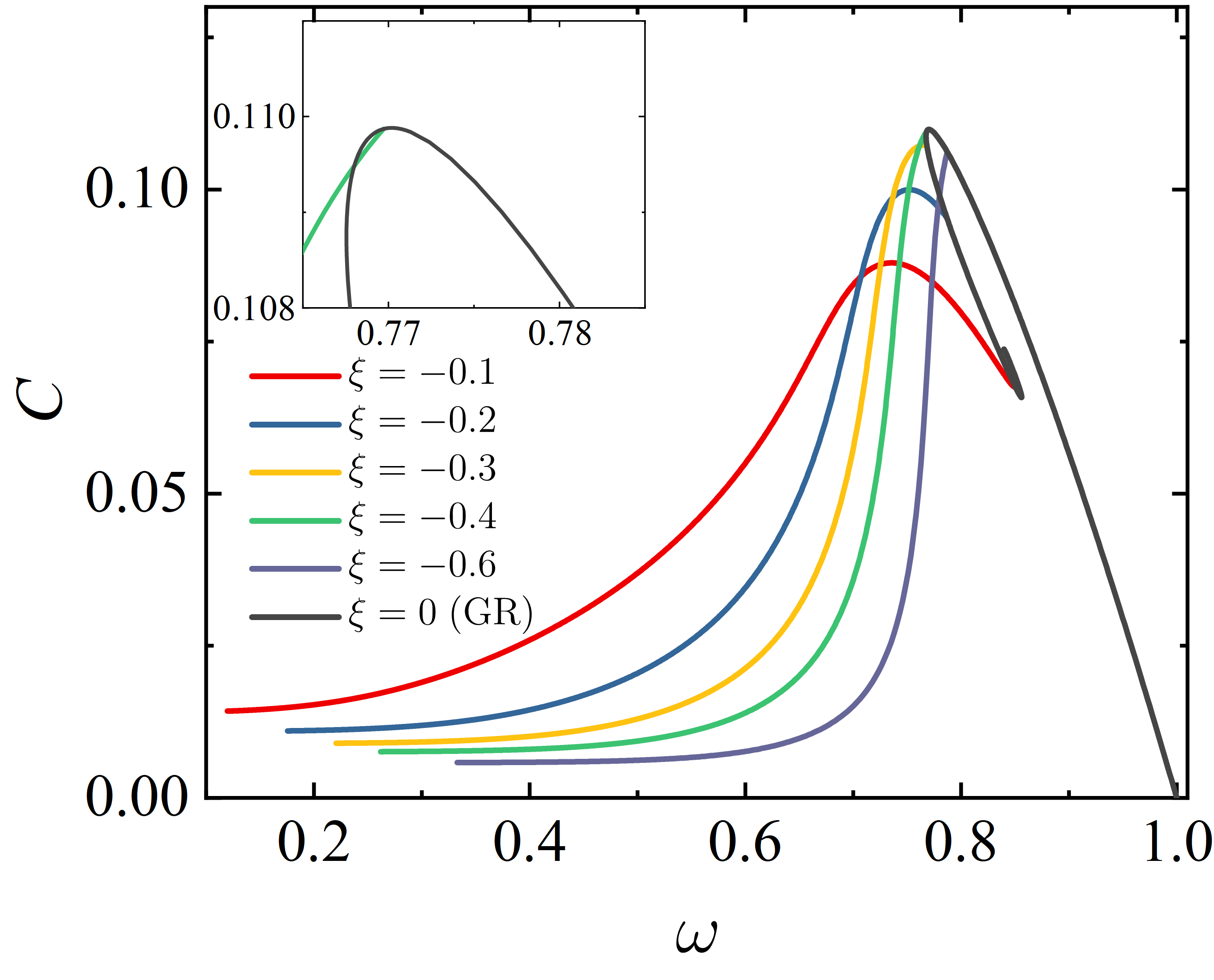}
            }	 
  		\end{center}	
		\caption{The compactness $C$ of BSs for the case of $b=0$.}
	\label{fig:ZbNxC}	
		\end{figure}

Fig.~\ref{fig:ZbNxC} displays the relationship between compactness $C$ and frequency $\omega$ of BSs with $b=0$ for several values of $\xi$. The maximum compactness is comparable to, but does not exceed, that of mini BSs in GR, $C\sim0.1$. Similarly to the $b=1$ case with $\xi<0$, these solutions have relatively low compactness at low frequencies despite their large masses, suggesting a diffuse spatial distribution.
  
\section{CONCLUSION}\label{sec:conclusion}

In this work, we investigate boson stars in vector-tensor gravity with a purely timelike vector field. Without imposing additional constraints on the vacuum configuration of the vector field, we obtain a class of regular BSs with distinctive features. Given the invariance of the model under the transformation $B_\mu\rightarrow-B_\mu$, the solutions can be classified according to the asymptotic value $b$ of the vector field function $B(r)$: $b>0$ and $b=0$. 

In the case of $b>0$, the coupling parameter $\xi$ of the solutions can be either positive or negative. The solutions with $\xi>0$ exhibit a frequency dependence similar to that of BSs in GR, whereas those with $\xi<0$ differ significantly from their GR counterparts. For BSs with $\xi<0$, their frequencies can be lower than those of the corresponding BSs in GR, and these low-frequency solutions have masses and particle numbers far exceeding the maximum mass and particle number of mini BSs in GR. Meanwhile, the metric components $-g_{tt}$ and $g_{rr}$ can become very small. 

Moreover, for BSs with negative coupling constants, the maximum compactness can reach $C\sim0.5$ even when $|\xi|$ is very small, comparable to that of a Schwarzschild black hole. As the negative coupling parameter becomes more negative, the $M(\omega)$ curves gradually lose the spiral structure exhibited by those of mini BSs in GR, while the binding energy decreases. Eventually, the binding energy is negative for nontrivial BS solutions at all frequencies. This indicates that negative coupling parameters favor the formation of gravitationally bound solutions.

For the case $b=0$, we find BS solutions with a nontrivial vector field only for $\xi<0$. Their masses can also far exceed the maximum mass of mini BSs in GR. Unlike the $b\neq0$ case, as the frequency approaches its maximum value, the vector field gradually vanishes, and the solutions continuously approach pure scalar BSs in GR rather than a trivial solution with zero mass.

Finally, we emphasize that although some solutions have negative binding energy, this does not guarantee their stability against perturbations. Indeed, excited-state BSs are unstable even when they are energetically bound~\cite{Balakrishna:1997ej}, though sufficiently strong self-interactions can stabilize them~\cite{Sanchis-Gual:2021phr,Brito:2023fwr}. Further work is needed to examine the dynamical stability of the solutions obtained here. It would also be interesting to investigate the effects of specifying the vector potential explicitly and to explore the observational signatures of these BSs, particularly for highly compact configurations.

    \section*{ACKNOWLEDGMENTS}
	We thank Jia-Zhou Liu for helpful discussions. This work is supported by the National Natural Science Foundation of China (Grant Nos.~12675069, 12275110, 12247101 and 12475062), the Fundamental Research Funds for the Central Universities (Grant No. lzujbky-2024-eyt02), and the National Key Research and Development Program of China (Grant Nos.~2022YFC2204101 and 2020YFC2201503). K. Yang also acknowledges the support of the Natural Science Foundation of Chongqing (Grant No.~CSTB2024NSCQ-MSX0358).
    
\appendix
\section{CONVERGENCE TEST}\label{apA}
We perform a convergence test of our code in this appendix. In general, the numerical results of a given system should obey the following convergence rule:
\begin{equation}
\left|A_h-A\right|\propto h^p,
\label{eq:converse}
\end{equation}
where $A_h$ is the numerical result and $A$ is the exact solution, $h$  denotes the numerical resolution, and $p$ is the convergence order. Taking three different resolutions from coarse to fine, denoted as $h_l$, $h_i$, $h_h$, according to Eq.~\eqref{eq:converse}, we have:
\begin{equation}
\left|\frac{A_{h_l}-A_{h_i}}{A_{h_i}-A_{h_h}}\right|=\left|\frac{h^p_l-h^p_i}{h^p_i-h^p_h}\right|=Q,
\label{eq:order}
\end{equation}
where $Q$ is referred to as the convergence factor.

	\begin{figure}[!htbp]
		\begin{center}
		\subfigure{ 
			\includegraphics[width=7.5cm, angle =0]{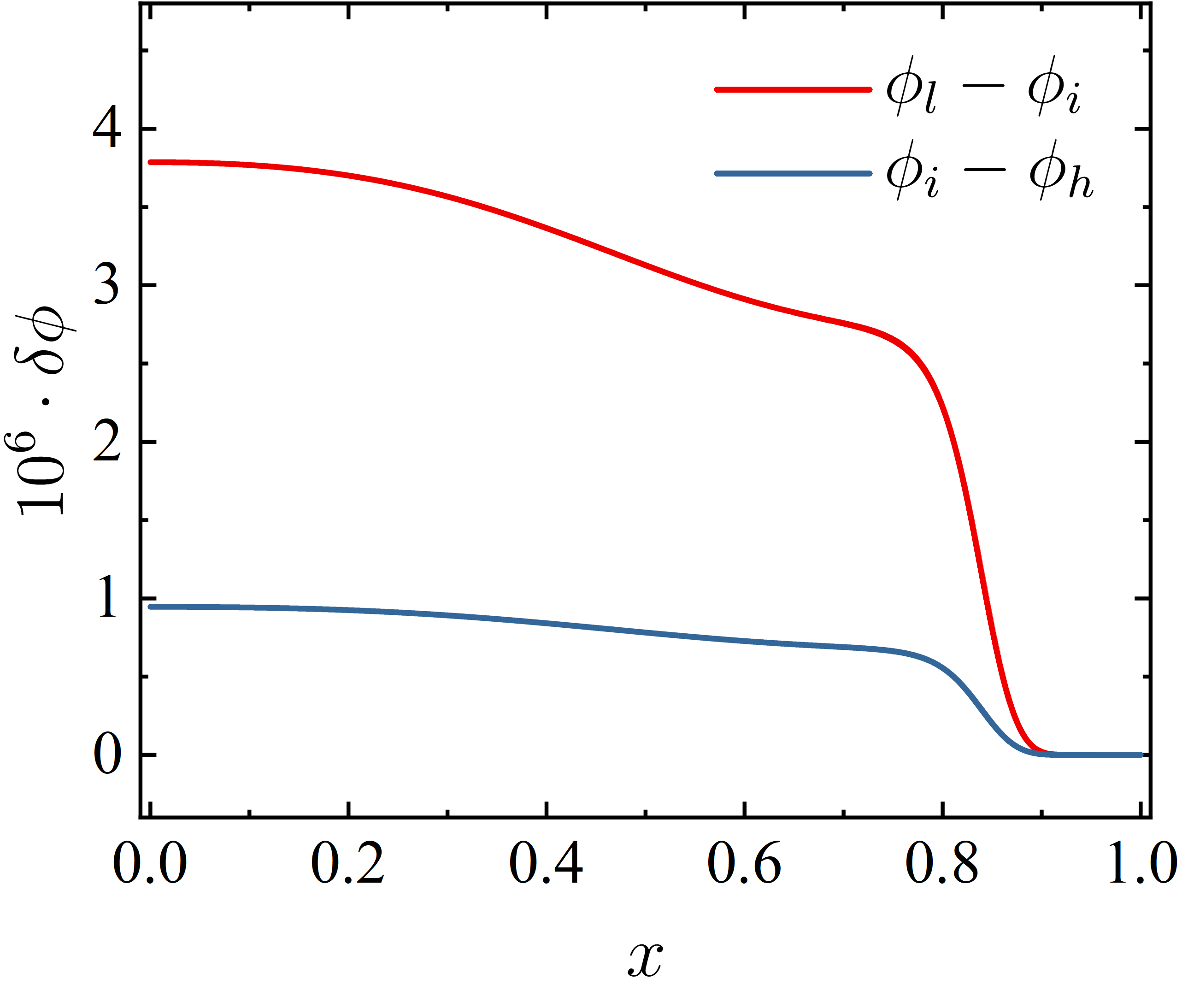}
		}	 	 	
  		\end{center}	
		\caption{Convergence test for the scalar function $\phi$ with $\omega=0.6$, $b=1$, and $\xi=-0.1$. The red and blue curves show the residuals between successive resolutions: coarse–intermediate ($\phi_l - \phi_i$) and intermediate–high ($\phi_i - \phi_h$), respectively.}	
        \label{fig:con}
		\end{figure}

For numerical solutions of boson stars in this work, we carry out a convergence test using the scalar function $\phi(x)$. Three different grid resolutions are employed, specified by the number of grid points $N$: coarse ($N_l=1000$), medium ($N_i=2000$), and fine ($N_h=4000$). The numerical resolution $h$ is defined as $h=1/N$. As illustrated in Fig.~\ref{fig:con}, the computed convergence factor defined in Eq.~\eqref{eq:order} is $Q\approx4$, which indicates that the numerical error is well controlled and the results obtained with $1000$ grid points are reliable. According to Eq.~\eqref{eq:order}, this convergence factor corresponds to a second‑order convergence rate.

\end{document}